\documentclass[11pt,reqno]{amsart}
\pdfoutput=1

\usepackage{amsmath, amsthm, amssymb, mathtools, mathrsfs}
\usepackage[foot]{amsaddr}
\usepackage{dsfont}
\usepackage{graphicx}
\usepackage{enumitem}
\usepackage{fullpage}
\usepackage[pdftex]{hyperref}
\usepackage{physics}
\usepackage[capitalize]{cleveref}
\usepackage{subcaption}
\usepackage{soul}[color=red]
\usepackage[bibstyle=alphabetic, backend=biber, sorting=nyt, citestyle=alphabetic, giveninits, url=false, maxbibnames=99, maxalphanames=4, minalphanames=3]{biblatex} 
\DeclareSortingNamekeyTemplate{
  \keypart{\namepart{family}}
  \keypart{\namepart{given}}
  \keypart{\namepart{suffix}}
  \keypart{\namepart{prefix}}
}
\renewbibmacro{in:}{}

\DeclareSourcemap{
  \maps[datatype=bibtex]{
    \map{
      \step[fieldset=issn, null]
    }
  }
}

\usepackage[toc,page]{appendix}

\usepackage{tikz}
\usetikzlibrary{calc}
\usetikzlibrary{arrows,backgrounds}
\usetikzlibrary{arrows.meta, bending, positioning}

\newcommand{\tikzmath}[2][]
{\vcenter{\hbox{\begin{tikzpicture}[#1]#2\end{tikzpicture}}}
}

\usetikzlibrary{decorations,decorations.pathreplacing,decorations.markings}

\tikzset{snake it/.style={decorate, decoration=snake}}
\tikzset{super thick/.style={line width=3pt}}

\tikzstyle{mid>}=[decoration={markings, mark=at position 0.5 with {\arrow{>}}}, postaction={decorate}]
\tikzstyle{mid<}=[decoration={markings, mark=at position 0.5 with {\arrow{<}}}, postaction={decorate}]
\tikzstyle{knot}=[preaction={super thick, white, draw}]
\tikzstyle{gray knot}=[preaction={super thick, gray!25, draw}]

\usepackage{amsmath, amsthm, amssymb, mathtools, mathrsfs}

\usepackage{xcolor}
\definecolor{rufous}{HTML}{A81C07}
\definecolor{azure}{HTML}{007fff}
\definecolor{OliveGreen}{HTML}{6D712E}
\definecolor{boysenberry}{HTML}{873260}
\definecolor{violet}{RGB}{148,0,211}
\definecolor{salmon}{HTML}{ff8c69}
\definecolor{DarkGreen}{RGB}{0,150,0}
\definecolor{NewOliveGreen}{HTML}{7DA12E}
\definecolor{CURed}{HTML}{E4251B}
\definecolor{AroDarkGreen}{HTML}{3da542}
\definecolor{AroLightGreen}{HTML}{a7d379}
\definecolor{AroGray}{HTML}{a9a9a9}
\definecolor{AcePurple}{HTML}{800080}
\definecolor{LightPurple}{HTML}{DAB1DA}

\newcommand{\Span}{\operatorname{span}}

\newcommand{\set}[2]{\left\{ #1 : #2 \right\}}

\newcommand{\Ad}{\operatorname{Ad}}
\newcommand{\id}{\operatorname{id}}

\newcommand{\placeholder}{\,\cdot\,}

\def\semicolon{;}
\def\applytolist#1{
    \expandafter\def\csname multi#1\endcsname##1{
        \def\multiack{##1}\ifx\multiack\semicolon
            \def\next{\relax}
        \else
            \csname #1\endcsname{##1}
            \def\next{\csname multi#1\endcsname}
        \fi
        \next}
    \csname multi#1\endcsname}

\def\calc#1{\expandafter\def\csname c#1\endcsname{{\mathcal #1}}}
\applytolist{calc}QWERTYUIOPLKJHGFDSAZXCVBNM;
\def\bbc#1{\expandafter\def\csname bb#1\endcsname{{\mathbb #1}}}
\applytolist{bbc}QWERTYUIOPLKJHGFDSAZXCVBNM;
\def\bfc#1{\expandafter\def\csname bf#1\endcsname{{\mathbf #1}}}
\applytolist{bfc}QWERTYUIOPLKJHGFDSAZXCVBNM;
\def\sfc#1{\expandafter\def\csname s#1\endcsname{{\sf #1}}}
\applytolist{sfc}QWERTYUIOPLKJHGFDSAZXCVBNM;
\def\fc#1{\expandafter\def\csname f#1\endcsname{{\mathfrak #1}}}
\applytolist{fc}QWERTYUIOPLKJHGFDSAZXCVBNM;
\def\rmc#1{\expandafter\def\csname rm#1\endcsname{{\mathrm #1}}}
\applytolist{rmc}QWERTYUIOPLKJHGFDSAZXCVBNM;
\def\scrc#1{\expandafter\def\csname scr#1\endcsname{{\mathscr #1}}}
\applytolist{scrc}QWERTYUIOPLKJHGFDSAZXCVBNM;

\newcommand{\supp}{\operatorname{supp}}

\renewcommand{\norm}[1]{\|#1\|}

\newcommand{\loc}{\operatorname{loc}}

\hypersetup{
    colorlinks=true,                            
    linkcolor=AroDarkGreen,                          
    citecolor=gray!75!white,                          
    filecolor=red,                           
    urlcolor=AroLightGreen!90!black                             
}

\theoremstyle{plain}
\newtheorem{thm}{Theorem}[section]

\newtheorem{cor}[thm]{Corollary}
\newtheorem{lem}[thm]{Lemma}
\newtheorem{prop}[thm]{Proposition}

\theoremstyle{definition}
\newtheorem{defn}[thm]{Definition}

\newtheorem{rem}[thm]{Remark}

\numberwithin{equation}{section}

\title{Approximate Haag duality is almost exact}
\author{Ruizhi Liu$^{1,2}$, Lauritz van Luijk$^{1,3}$, Pieter Naaijkens$^4$, Yoshiko Ogata$^5$, Alexander Stottmeister$^6$, Daniel Wallick$^6$, Henrik Wilming$^6$}

\address{$^1$ Perimeter Institute for Theoretical Physics, 31 Caroline Street North, Waterloo, Ontario, N2L 2Y5, Canada}
\address{$^2$Department of Mathematics and Statistics, Dalhousie University, 6316 Coburg Road, Halifax, Nova Scotia, B3H 1Z9, Canada}
\address{$^3$Institute for Quantum Computing, University of Waterloo, 200 University Avenue West, Waterloo, Ontario, N2L 3G1, Canada}
\address{$^4$ School of Computational and Mathematical Sciences, Cardiff University, Senghennydd Road, Cardiff, CF24 4AG, United Kingdom}
\address{$^5$ Research Institute for Mathematical Sciences, Kyoto University, Kyoto 606-8502, Japan}
\address{$^6$ Leibniz Universit\"{a}t Hannover, Institut f\"{u}r Theoretische Physik, Appelstra\ss{}e 2, 30167 Hannover, Germany}
\date{\today}
\begin{document}
\begin{abstract}
Haag duality (HD) is an essential ingredient for the rigorous study of topological order and large-scale entanglement properties of quantum spin systems in the infinite volume. 
It has been unclear for some time whether it is an invariant of two-dimensional gapped phases of matter. 
As a consequence, a weakened version called approximate Haag duality (AHD) has been introduced by Ogata. 
AHD is a phase property, but examples where AHD holds but HD fails have been missing. This leaves open whether AHD might already imply HD. 
We reformulate AHD in a simple way and show that it implies HD for almost all conic bipartitions of a spin system.
We provide two examples, the cluster state and a modified toric code, where AHD holds but HD fails for some cones. 
We describe the failure mechanism in detail and, in the case of the cluster state, connect it to subsystem symmetries and show that the failure of HD persists throughout a subsystem-symmetry protected phase. 
\end{abstract}
\maketitle

\tableofcontents
\clearpage

\section{Introduction and overview}
Haag duality is an essential tool in the operator-algebraic approach to quantum physics, with applications ranging from relativistic quantum field theories to quantum spin systems.
Originating in the Haag--Kastler approach to quantum field theory \cite{MR165864}, it can be understood as a strengthening of locality.
Consider the von Neumann algebra $\mathcal{R}(\Lambda)$ generated by the observables localized in some region $\Lambda$ of space (or space-time).
We can similarly consider $\mathcal{R}(\Lambda^c)$, where $\Lambda^c$ is the complement (resp.\ causal complement) of $\Lambda$.
From locality (also called micro-causality in QFT), it follows that $\mathcal{R}(\Lambda) \subseteq \mathcal{R}(\Lambda^c)'$.
Haag duality is the statement that the inclusion is an equality. 

Haag duality initially arose in the study of superselection sectors of algebraic quantum field theories or conformal nets in the Doplicher--Haag--Roberts approach (see~\cite{MR1405610} for an overview).
More recently, these techniques have been adapted to quantum spin systems on discrete lattices~\cite{MR2804555,MR4362722,MR4927814,MR4998903,kato2026entanglement}, and the category of superselection sectors has been determined explicitly in a wide range of examples~\cite{MR3426207, MR4884427, MR4927817, MR4998297, 2511.21521, 2603.01936, 2601.12409}.
These examples are all motivated by the study of gapped phases of quantum matter, in particular those with topological order.
For such models one needs Haag duality for cone (or cone-like) regions of the lattice to hold in the GNS representation of a chosen ground state (typically, the unique frustration-free or translation-invariant one).
Initially, this was only shown to hold for abelian quantum double models~\cite{MR2956822,MR3426207}. 
Recent work has drastically improved this by showing that it holds for a large class of models, including for example all Levin--Wen string-net models~\cite{2509.23734,2605.10693,kato2026entanglement}, and can be characterized through an entropic criterion \cite{2609.13550}.
The latter result connects Haag duality to approximate quantum Markovianity: Haag duality holds for a region $\Lambda$ in the sector of a pure state if and only if a finite disk and its buffered exterior become conditionally independent when conditioning on the part of $\Lambda$ in the buffer, in the limit where the buffer becomes large.

In parallel, Haag duality has become an important property in the context of entanglement theory of systems with infinitely many degrees of freedoms. Such systems can carry entanglement properties which strictly go beyond those of finite systems, for example embezzlement of entanglement \cite{vandamUniversalEntanglementTransformations2003,clevePerfectEmbezzlementEntanglement2017,vanluijkEmbezzlementEntanglementQuantum2024,vanluijkRelativisticQuantumFields2024}. These entanglement properties can be put into a one-to-one correspondence with the classification of factors into types and subtypes \cite{vanluijkEmbezzlementEntanglementQuantum2024,vanluijkPureStateEntanglement2025,van_luijk_entanglement_2025}. All of these results require Haag duality. 
Recently, it has been shown that Haag duality is equivalent to the principle of uniqueness of purifications \cite{MR5026085}, which is also essential in finite-dimensional entanglement theory, while failure of Haag duality has been connected to the problem of quantum steering \cite{luijkQuantumSteeringEquivalent2026}. 
The equivalence of Haag duality with uniqueness of purifications can in particular be used to provide simple and physically transparent arguments for the failure of Haag duality. 
We will make extensive use of this in the examples below.\footnote{We will only be concerned with the von Neumann-algebraic setting, where the algebras of interest depend on how the observable algebra is represented on a Hilbert space.
For some applications, \emph{algebraic} Haag duality is sufficient.
This is a property of the $\rm{C}^*$-algebra of quasi-local observables, see e.g.~\cite{MR1463825,MR4814692,MR4944140}.
}

For one-dimensional spin systems several results are available that settle Haag duality for half-chain algebras.
Gapped spin chains always fulfill Haag duality \cite{matsuiBoundednessEntanglementEntropy2013} and it has also been shown to hold for critical spin chains that are dual to critical quasi-free fermionic systems \cite{keylEntanglementHaagdualityType2006,vanluijkCriticalFermionsAre2025}. 
More generally, it is shown in \cite{2609.13550} that Haag duality for translation-invariant spin chains is equivalent to vanishing entropy density. 
Stacking one-dimensional systems yields numerous examples of two-dimensional systems fulfilling Haag duality.

An interesting question is the relationship of Haag duality with topological order in two dimensional spin systems.
The proofs of Haag duality for explicit, topologically-ordered quantum spin systems are all for commuting-projector models. 
In the classification of gapped states of matter, these models correspond to fixed points under a renormalization group flow \cite{PhysRevLett.100.070404, PhysRevB.79.195123, MR4205236, MR5122658, 2404.05867}, which raises the question whether Haag duality is a property of the \emph{whole} gapped phase.
Below, we will mostly concerned with cone-like subsystems. In this context, an (open) cone $\Lambda\subset \bbR^2$ is characterized by an apex $a$, a unit vector $e_\Lambda$ in the direction of the axis of $\Lambda$ and an opening angle $\arg(\Lambda)$, which may be larger than $\pi$ as long as the cone does not cover the whole plane.
We denote by $\Lambda_\varepsilon$ the cone with the same apex and direction as $\Lambda$ but with opening angle $\arg(\Lambda_\varepsilon) = \arg(\Lambda)+2\varepsilon$ (cp.\ Fig.~\ref{fig:BasicConeConventions}).
The cone $\Lambda_{\varepsilon}$ can be understood as an ``angular buffer" of $\Lambda$.
A spin system on a lattice $\Gamma\subset \bbR^2$ with a choice of representation $\pi$ of the quasi-local algebra $\fA$ of the full system associates to each cone $\Lambda$ the von Neumann algebra $\cR(\Lambda) \coloneqq \pi(\fA(\Lambda \cap \Gamma))''$. We will similarly often simply write $\fA(\Lambda)$ instead of $\fA(\Lambda \cap \Gamma)$.

Intuitively, two states $\omega_0$ and $\omega_1$ on $\fA$ are said to be in the same phase if they can be connected with an automorphism $\alpha$ of $\fA$ such that $\omega_0 = \omega_1 \circ \alpha$, where $\alpha$ should be ``sufficiently local,'' e.g., it should satisfy a Lieb--Robinson-type bound \cite{PhysRevB.69.104431, PhysRevB.72.045141, MR2885611}.\footnote{Such $\alpha$ can be thought of as generalizations of finite-depth quantum circuits.}
Even though $\alpha$ is an automorphism, this does not immediately answer the question of whether Haag duality is a property of the phase.
Suppose that $\pi_0$ is the GNS representation of $\omega_0$.
Then Haag duality for $\cR(\Lambda) = \pi_0(\fA(\Lambda))''$ does not automatically imply Haag duality for the representation $\pi_1 = \pi_0 \circ \alpha$ of $\omega_1$, since $\alpha$ may not preserve the cone algebra $\fA(\Lambda)$, and there is no reason the weak closures of $\pi_0(\fA(\Lambda))$ and $\pi_1(\fA(\Lambda))$ should be related.
Fortunately, the locality properties of $\alpha$ give us enough control to prove a weaker statement, namely that \emph{approximate} Haag duality is an invariant of the phase~\cite{MR4362722}.
Roughly speaking, this replaces equality of the commutant with the following weaker statement:
\[
    u \cR(\Lambda^c)' u^* \subseteq \cR(\Lambda_\varepsilon-x e_\Lambda ).
\]
Here $u$ is some unitary on the representation space of $\pi_0$, and $\Lambda_\varepsilon-x e_\Lambda$ is a suitable enlargement of the cone $\Lambda$ translated over a distance $x$ along its central axis $e_\Lambda$. 
This unitary can be approximated by one in the algebra $\cR(\Lambda_\delta - t e_\Lambda)$ for any $\delta > 0$, where the error goes to 0 as $t \to \infty$.
This weaker version is enough to do the superselection sector analysis, and one finds that it is an invariant of the phase.
We refer the reader to~\cite{MR4362722} for more details.

Although approximate Haag duality is sufficient for the sector analysis, it does complicate the analysis significantly, as one has to keep track of certain error bounds. 
In addition, the quantum information-theoretic meaning of approximate Haag duality is rather unclear.
Furthermore, one can construct spin models where both Haag duality and approximate Haag duality fail~\cite{2609.01267},
but as far as we are aware, no examples have been published where Haag duality fails but approximate Haag duality holds.\footnote{It is well known that Haag duality can fail in quantum field theory, see for example \cite{Roberts1974}.}
This naturally leads to the following questions:
\begin{enumerate}[label=(\roman*)]
    \item Does approximate Haag duality already imply Haag duality?
    \item If not,
    what is the reason that Haag duality fails, but approximate Haag duality does not?
    \item What is the quantum information-theoretic interpretation of approximate Haag duality?
\end{enumerate}
One of the main results of this paper is that the answer to the first question is that, for most applications, Haag duality is enough.
More precisely, we show that approximate Haag duality implies Haag duality for almost all cones.
This is enough to do sector theory.
Nevertheless, we construct simple examples where Haag duality \emph{does} fail, but approximate Haag duality holds.
It turns out that failure of Haag duality is ``controlled'' in a sense, and related to 
subsystem symmetry protected topological (SSPT) invariants in two spatial dimensions.
In regard to the third question we show that approximate Haag duality is equivalent to an approximate form of uniqueness of purifications.

We now provide a more detailed overview of the results and start by explaining in which sense approximate Haag duality is equivalent to Haag duality for almost all cones. 
\clearpage
\begin{thm}[{Informal, cp.~\cref{thm:CharacterizingAHD}}]
The following are equivalent:
\begin{enumerate}
    \item Approximate Haag duality holds.
    \item For any cone $\Lambda$ and $\varepsilon > 0$, we have $\cR(\Lambda^c)' \subseteq \cR(\Lambda_\varepsilon)$.
    \item 
    Every ``angular-buffered" inclusion of cones $\Lambda_1 \subset \Lambda_2$ admits an intermediate cone for which Haag duality holds.\footnote{By ``angular-buffered" we mean there exists $\varepsilon > 0$ such that $\Lambda_1 \subset (\Lambda_1)_{\varepsilon} \subset \Lambda_2$.}
      \item For every apex $a$ and direction $e_v$, strict Haag duality holds for all but at most countably many cones with the same apex and direction.
\end{enumerate}
\end{thm}

As mentioned above, Haag duality for a cone $\Lambda$ is equivalent to the uniqueness of purifications property, which says that for any two unit vectors $\xi,\eta\in \cH$ whose $\Lambda^c$-marginals coincide, i.e.,
\begin{align}\label{eq:intro-equal-marginal}
\langle \xi, x\xi\rangle = \langle\eta,x \eta\rangle,\qquad x\in \cR(\Lambda^c),
\end{align}
and any $\varepsilon > 0$, there exists a unitary $u_\varepsilon\in \cR(\Lambda)$ such that $|\langle \xi, u_\varepsilon \eta\rangle| \geq 1-\varepsilon$.  That is, any two purifications of the same state on $\cR(\Lambda^c)$ are related by a unitary in $\cR(\Lambda)$. Approximate Haag duality means that the unitary $u_\varepsilon$ can be localized in $\Lambda_\varepsilon$:

\begin{prop} The following are equivalent:
\begin{enumerate}
    \item Approximate Haag duality holds. 
    \item If $\Lambda$ is any cone and $\xi,\eta \in \cH$ are unit vectors that have the same $\Lambda^c$-marginal (see \eqref{eq:intro-equal-marginal}), 
    then, for every $\varepsilon>0$, there exists a unitary $u_\varepsilon \in \cR(\Lambda_\varepsilon)$ such that
    \begin{equation}
        |\langle\xi, u_\varepsilon\eta\rangle|>1-\varepsilon.
    \end{equation}
\end{enumerate}
\end{prop}

The two results above show that in many respects approximate Haag duality is almost as good as strict Haag duality. That raises the question whether Haag duality can fail while approximate Haag duality is satisfied. We provide two examples for this behavior. 
The first example is the \emph{cluster state}, which plays a central role in the measurement-based approach to quantum computation \cite{PhysRevLett.86.5188,raussendorfMeasurementbasedQuantumComputation2003a} and is known to display ``spurious'' topological entanglement entropy \cite{PhysRevLett.122.140506} that can be connected to a subsystem symmetry, which is also central for its computational power \cite{PhysRevLett.122.090501}.
The subsystem symmetry corresponds to strings of Pauli $X$ operators acting on diagonals of the lattice and which leave the cluster state invariant. 

The cluster state can be prepared by preparing all spins on a cubic lattice in the $\ket{+}$ eigenstate of the Pauli $X$ operator and then applying controlled-$Z$ operations between all neighboring qubits. It is a pure, translation-invariant state on the quasi-local algebra. 
Since the preparation procedure is a finite-depth quantum circuit, approximate Haag duality holds by~\cite[Prop. 1.3]{MR4362722}. 
 \begin{prop}[Informal]
    In the GNS representation of the cluster state, Haag duality holds for a cone $\Lambda$ if and only if none of its bounding rays have slope $\pm 1$. The failure of Haag duality for cones with bounding rays of slope $\pm 1$ persists after applying any finite-depth quantum circuit whose gates commute with the subsystem symmetry operators. 
\end{prop}
The essence of our proof is a simple argument showing that uniqueness of purifications fails due to the existence of the subsystem symmetry operators. 
We moreover provide a detailed characterization of the irreducible subfactor inclusions $\cR(\Lambda) \subset \cR(\Lambda^c)'$ as crossed products and connect them to quantum steering.

Our second example is a modification of the surface code. We consider the standard toric code \cite{MR1951039} in the infinite volume, but apply controlled-$X$ (CNOT) gates in the vertical direction between neighboring spins on every second row of qubits (i.e., the gates do not overlap in space).
We thus obtain a state in the same gapped phases as the toric code. 
The state is translation-invariant in the horizontal direction, but only translation-invariant with period $2$ in the vertical direction. 
With an argument that is almost identical to that of the cluster state, we show:
\begin{prop}[Informal]
In the modified toric code, Haag duality fails for every cone where one of bounding rays is horizontal and bisects the applied CNOT gates.
\end{prop}

One can also construct a region resembling a cone for which the usual toric code fails Haag duality. 
This region is obtained by adding a disjoint path of edges to the cone $\Lambda$. 
Since this region is disconnected, Haag duality fails for the same reason it does for two disjoint cones \cite{MR3135456, 1608.02618, MR5026085}.
However, finitely many edges can be added to the region to make it connected, and this process does not affect the failure of Haag duality.

Finally, the failure of Haag duality can be connected to the concept of \emph{quantum steering}:
Consider a bipartition of the lattice into regions $A$ and $B$ with associated von Neumann algebras $\cR(A)$ and $\cR(B)$, and the GNS vector $\Omega \in \cH$. We assume that the representation is irreducible, so that $\cR(A)\vee \cR(B) = B(\cH)$.
Any measurement apparatus modeled by a POVM $(e_x)_{x\in X}$ in $\cR(B)$ (i.e., $e_x \geq 0$ and $\sum_x e_x=1$ strongly) induces an ensemble decomposition 
\begin{align}
    \omega_{A,x} = \langle \Omega, \placeholder e_x \Omega\rangle|_{\cR(A)}
\end{align}
of the marginal state $\omega_A = \langle \Omega,\placeholder \Omega\rangle|_{\cR(A)}$ on  $\cR(A)$. 
If all ensemble decompositions of $\omega_A$ may be obtained in this way, we say that \emph{$B$ can steer $A$} (relative to $\Omega)$. 
Steering is not a symmetric relation and it was recently shown in \cite{luijkQuantumSteeringEquivalent2026} that $B$ can steer $A$ if and only if there exists a normal conditional expectation $E : \cR(B)' \to \cR(A)$ such that $\hat \omega_A = \omega_A \circ E$, where $\hat\omega_A = \langle \Omega,\placeholder \Omega\rangle|_{\cR(B)'}$.
In particular, steering in both directions is possible if and only if Haag duality holds.
By analyzing the subfactor inclusions of the cluster state, in the final section we provide a sketch of a proof of the following proposition:

\begin{prop}[Informal]
    Consider the cluster state on the infinite plane and a cone $\Lambda$. If $\Lambda$ is a diagonal half-plane neither $\Lambda$ can steer $\Lambda^c$ nor $\Lambda^c$ can steer $\Lambda$. If $\Lambda$ has one bounding ray of slope $\pm 1$ and $\arg \Lambda < \pi$, then $\Lambda^c$ can steer $\Lambda$, but $\Lambda$ cannot steer $\Lambda^c$.
    If both bounding rays have slopes $\neq \pm 1$, then steering is possible in both directions because Haag duality holds.
\end{prop}
We thus see that the cluster state realizes all possibilities in regard to steering.

\vspace{\baselineskip}
\noindent\textbf{Use of large language models.}
The manuscript is entirely written by us.
The conceptual work, in particular the physical discussion, is entirely based on discussions between the authors.

Most technical results of this paper, in particular the reformulation of approximate Haag duality in terms of inclusions involving dual algebras, and the corollary that approximate Haag duality implies exact Haag duality for generic cones, were discovered using AI. 
All proofs have been reworked by us and, in many cases, are quite different from the initial proofs found by AI.

The cluster state example was initially discovered with AI and announced (without proof) to AS, DW and HW, who then came up with the proofs based on the failure of uniqueness of purifications that are now discussed in \cref{sec:ClusterState} as well most of the results in~\cref{sec:cluster-state}. 
However, the arguments used to show that the actions by the unitaries discussed in~\cref{sec:cluster-state} are outer, specifically \cref{lem:UnitariesGivingOuterActions} and the last sentence of \cref{thm:InclusionsForClusterState}, were worked out by AI.
The results in \cref{sec:ClusterStateHD-GenericCones} about generic cones were initially discovered without AI, but the specific proof technique used in \cref{sec:ClusterStateHD-GenericCones} is based on a flawed argument found by AI that was corrected by the authors. 
The SSPT invariance of the violation of Haag duality for the cluster state was worked out without AI.
The surface code-based example in \cref{sec:toric-code-example} was discovered using AI, but again the argument based on uniqueness of purifications was worked out by the authors.
The equivalence between approximate Haag duality and approximate uniqueness of purifications was also discovered by the authors. 
\cref{fig:BasicConeConventions} and \cref{fig:IntervalForCone} were created using AI.
Additionally, we used AI to review the manuscript.

\vspace{\baselineskip}
\noindent\textbf{Acknowledgments.}
We would like to thank Paul Herringer, Robert Raussendorf, and Jinmin Yi for helpful conversations. 
Paul Herringer was instrumental to our understanding of SSPT phases, and the idea behind \cref{prop:SSPTInvarianceOfUoPViolation} was pointed out by him. 
As we were finishing up our manuscript, we learned that Siddharth Vadnerkar had also obtained many of the results in this paper with the help of AI.

\vspace{\baselineskip}
\noindent\textbf{Funding.}
Research at Perimeter Institute and the University of Waterloo is supported in part by the Government of Canada through the Department of Innovation, Science and Economic Development and by the Province of Ontario through the Ministry of Colleges and Universities.

RL is supported by the Simons Collaboration on Global Categorical Symmetries through Simons Foundation grant 888996.

Funded by the European Union. Views and opinions expressed are however those of the authors only and do not necessarily reflect those of the European Union or the European Research Council Executive Agency. Neither the European Union nor the granting authority can be held responsible for them.
This work is supported by an 
ERC grant (ERC StG LargEnt, 101219447, \href{https://doi.org/10.3030/101219447}{DOI:10.3030/101219447}).
Funded by zukunft.niedersachsen, the joint science funding program of the
Lower Saxony Ministry of Science and Culture and the Volkswagen Foundation.

PN, YO, AS, DW and HW would like to thank the Isaac Newton Institute for Mathematical Sciences, Cambridge, for support and hospitality during the program \emph{Mathematics of many-body entanglement}, where work on this paper was undertaken. This work was supported by EPSRC grant EP/Z000580/1.

YO is supported by
JSPS KAKENHI under Grant No JP22H01127.

\section{Simplifying approximate Haag duality}
We first discuss the operator algebraic approach to quantum lattice models \cite{MR887100,MR1441540,MR3617688}.
We let $\Gamma$ denote a 2-dimensional infinite lattice. 
For every $s \in \Gamma$, we associate a finite-dimensional Hilbert space $\cH_s \coloneqq \bbC^{d_s}$, where $d_s > 1$. 
For a finite region $F \subset \Gamma$, we set $\cH_F \coloneqq \bigotimes_{s \in F} \cH_s$ and $\fA(F) \coloneqq B(\cH_F) = \bigotimes_{s \in F} M_{d_s}$.
Note that for $F_1 \subset F_2$ we have a unital inclusion $\fA(F_1) \subset \fA(F_2)$ given by tensoring with the identity on $F_2 \setminus F_1$. 
We can therefore define the following algebras:
\begin{equation}
\fA_{\loc}
\coloneqq
\bigcup_{F \subset \Gamma \ \text{finite}} \fA(F),
\qquad\qquad
\fA
\coloneqq
\overline{\fA_{\loc}}^{\|\cdot \|}. 
\end{equation}
We term $\fA_{\loc}$ the algebra of \emph{local observables} and term $\fA$ the \emph{quasi-local algebra}. 
Similarly, for an arbitrary region $S \subset \Gamma$, we define 
\begin{equation}
\fA(S)_{\loc}
\coloneqq
\bigcup_{F \subset S \ \text{finite}} \fA(F),
\qquad\qquad
\fA(S)
\coloneqq
\overline{\fA(S)_{\loc}}^{\|\cdot \|}. 
\end{equation}
In what follows, we consider a pure state $\omega \colon \fA \to \bbC$ and its GNS representation $(\pi, \cH, \Omega)$.
For a region $S \subset \Gamma$, we define $\cR(S) \coloneqq \pi(\fA(S))''$. 
If $S \subset \bbR^2$, we will write $\fA(S)$ and $\cR(S)$ to denote $\fA(S\cap \Gamma)$ and $\cR(S \cap \Gamma)$ respectively.

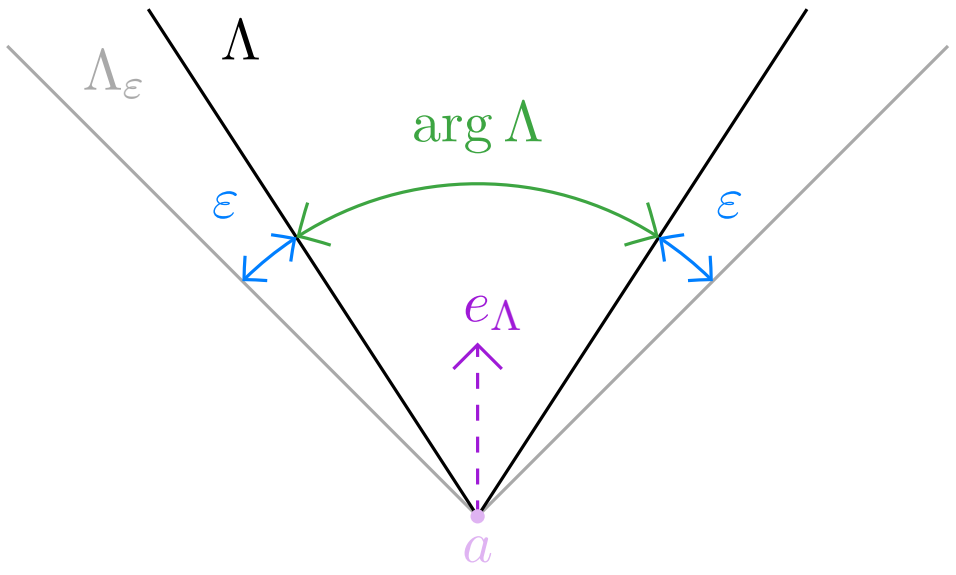
\begin{figure}[!ht]
\begin{subfigure}[t]{0.4\linewidth}
\centering
\begin{tikzpicture}
  \draw[line width=0.6pt, AroGray] (90+33+12:4.4) -- (0,0) -- (90-33-12:4.4);
  \node[AroGray, right=5pt] at (90+33+12:0.94*4.4) {$\Lambda_\varepsilon$};

  \draw[line width=0.6pt] (90+33:4) -- (0,0) -- (90-33:4);
  \node[right=6pt] at (90+33:0.94*4) {$\Lambda$};

  \draw[line width=0.6pt, {Straight Barb[length=1.6mm, bend]}-{Straight Barb[length=1.6mm, bend]}, AroDarkGreen]
    (90+33:2.2) arc[start angle=90+33, end angle=90-33, radius=2.2];
  \node[AroDarkGreen, above=2pt] at (90:2.2) {$\arg \Lambda$};

  \draw[line width=0.6pt, {Straight Barb[length=1.1mm, bend]}-{Straight Barb[length=1.1mm, bend]}, azure]
    (90-33:2.2) arc[start angle=90-33, end angle=90-33-12, radius=2.2];
  \node[azure] at (90-33-12/2:2.2+0.45) {$\varepsilon$};
  \draw[line width=0.6pt, {Straight Barb[length=1.1mm, bend]}-{Straight Barb[length=1.1mm, bend]}, azure]
    (90+33:2.2) arc[start angle=90+33, end angle=90+33+12, radius=2.2];
  \node[azure] at (90+33+12/2:2.2+0.45) {$\varepsilon$};

  \draw[violet!90!white, line width=0.6pt, dashed, -{Straight Barb[length=1.6mm]}]
    (0, 0) -- (0,1.15) node[above, xshift=3pt, inner sep=2pt] {$e_\Lambda$};

  \filldraw[violet!30!white] (0, 0) circle (0.04cm) node[below] {$a$};
\end{tikzpicture}
\caption{The angle $\arg\Lambda$, vector $e_\Lambda$, and cone $\Lambda_\varepsilon$ given a cone $\Lambda$ with apex $a$ and $\varepsilon > 0$.}
\label{fig:BasicConeConventions}
\end{subfigure}
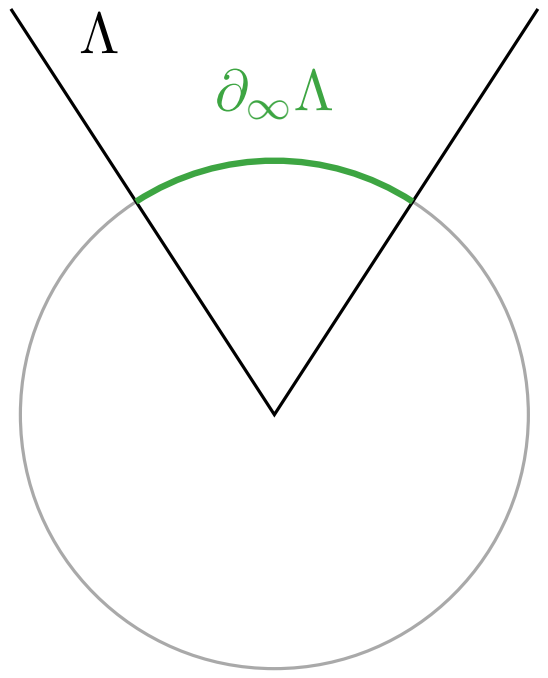
\hspace{5mm}
\begin{subfigure}[t]{0.4\linewidth}
\centering
\begin{tikzpicture}[scale=0.8]
  \draw[AroGray, line width=0.6pt] (0, 0) circle[radius=2.1];

  \draw[line width=0.6pt] (90+33:4) -- (0, 0) -- (90-33:4);
  \node[right=6pt] at (90+33:0.94*4) {$\Lambda$};

  \draw[AroDarkGreen, line width=1.2pt]
    (90+33:2.1) arc[start angle=90+33, end angle=90-33, radius=2.1];
  \node[AroDarkGreen, above=4pt] at (90:2.1) {$\partial_\infty\Lambda$};
\end{tikzpicture}
\caption{The closed interval $\partial_\infty \Lambda \subset S^1$ enclosed by the bounding rays of $\Lambda$.}
\label{fig:IntervalForCone}
\end{subfigure}
\caption{Notation conventions for cones.}
\label{fig:ConeConventions}
\end{figure}

We will usually be interested in the von Neumann algebra $\cR(\Lambda)$ when $\Lambda \subset \bbR^2$ is a cone.
We now establish our conventions for such cones (\cref{fig:ConeConventions}). 
We take a cone $\Lambda \subset \bbR^2$ to be an open cone.
In more detail, let $a$ denote the vertex of $\Lambda$, let $e_\Lambda$ be a unit vector in the direction of the axis of $\Lambda$, and let $\arg \Lambda$ denote the opening angle of $\Lambda$ (see \cref{fig:BasicConeConventions}). 
Then we have that 
\begin{equation}
\Lambda
\coloneqq
\set{a + r\hat{v} \in \bbR^2}{r > 0, \hat{v} \cdot e_\Lambda > \cos(\arg(\Lambda)/2)}.
\end{equation}
Here, $0 < \arg(\Lambda) < 2 \pi$, i.e.\ we also consider non-convex cones.
Additionally, as shown in \cref{fig:IntervalForCone}, we let $\partial_\infty\Lambda \subset S^1$ denote the closed interval enclosed by the bounding rays of $\Lambda$ \cite[Def.~A.5]{MR4927814} (with $S^1$ placed centered at the apex of $\Lambda$), and we let $(\partial_\infty \Lambda)^\circ$ denote the interior of $\partial_\infty \Lambda$.

We will frequently be concerned with angular widenings of cones. 
For a cone $\Lambda$ and $\varepsilon > 0$, we let $\Lambda_\varepsilon$ represent the angular widening of $\Lambda$ by $\varepsilon$ (see \cref{fig:BasicConeConventions}). 
More precisely, if $a$ is the apex of $\Lambda$, then we have that 
\begin{equation}
\Lambda_\varepsilon
\coloneqq
\set{a + r\hat{v} \in \bbR^2}{r > 0, \hat{v} \cdot e_\Lambda > \cos((\arg(\Lambda)/2)+\varepsilon)}.
\end{equation}

We now discuss Haag duality and approximate Haag duality for cones. 
We say that \emph{Haag duality} is satisfied for the cone $\Lambda$ if $\cR(\Lambda^c)' = \cR(\Lambda)$. 
The definition of approximate Haag duality is more complicated.

\begin{defn}[{\cite{MR4362722, 2511.08382}}]
\label[definition]{def:AHD}
We say that the net of von Neumann algebras $\cR(\Lambda) \subseteq B(\cH)$ satisfies \emph{approximate Haag duality} if the following holds: 
For any $\varphi \in (0, 2\pi)$ and $\varepsilon > 0$ satisfying $\varphi + 4 \varepsilon < 2\pi$, there exists $R > 0$ and decreasing functions $f_\delta(t)$ with $\lim_{t \to \infty} f_\delta(t) = 0$ satisfying the following:
\begin{enumerate}
\item 
For any cone $\Lambda$ with $\arg(\Lambda) = \varphi$, there is a unitary $u \in B(\cH)$ such that 
\begin{equation}
\label{eq:AHD}
u \cR(\Lambda^c)'u^*
\subseteq
\cR(\Lambda_\varepsilon - Re_\Lambda),
\end{equation}
\item 
For any $\delta > 0$ and $t \geq 0$, there exists $\tilde u_t \in \cR(\Lambda_{\varepsilon + \delta} - t e_\Lambda)$ such that 
\begin{equation}
\|u - \tilde{u}_t\| \leq f_\delta(t).
\end{equation}
\end{enumerate}
\end{defn}

Our first observation is that one does not need the unitary $u$ or the distance $R > 0$.
We note that for this proof it is important that we work with a proper quantum spin system, where the local algebras are type I factors.
This allows us to make local modifications to the regions without affecting Haag duality.
\begin{lem}
\label[lemma]{lem:AHD=SI}
Suppose approximate Haag duality holds.
Then for any cone $\Lambda$, we have $\cR(\Lambda^c)' \subseteq \cR(\Lambda_\varepsilon)$ for all $\varepsilon > 0$. 
\end{lem}

\begin{proof}
Since $\pi$ is irreducible we have $\pi(\fA)'' = B(\cH)$.
We first make the following observation. 
Let $F \subset \Gamma$ be a finite set. 
Then we have that $\pi(\fA(F)) = \cR(F) \subseteq B(\cH)$ is a type I factor, so we have that $B(\cH) \cong \cR(F) \otimes \cR(F^c)$. 
In particular, we have that $\cR(F)' = \cR(F^c)$. Let $\varphi_F$ be any state on $\cR(F)$. 
Then we have a contractive map $E_F \colon B(\cH) \to \cR(F^c) \subset B(\cH)$ given by $E_F = \varphi_F \otimes \id_{\cR(F^c)}$.

Now, let $\Lambda$ be a cone and let $\varepsilon > 0$. 
Choose $\varepsilon', \delta > 0$ small enough such that $\varepsilon' +\delta < \varepsilon$. 
Let $R, f_\delta(t), u, \tilde u_t$ be as in \cref{def:AHD} relative to the parameter $\varepsilon'$.
Since $\|u - \tilde{u}_t\| \leq f_\delta(t)$ and $\lim_{t \to \infty} f_\delta(t) = 0$, we have that $\tilde{u}_t \to u$ in norm.
We let $\Delta_t \coloneqq \Lambda_{\varepsilon'+\delta} - \max\{R,t\}e_\Lambda$. 
By the definition of approximate Haag duality, we have $u\cR(\Lambda^c)'u^* \subseteq \cR(\Delta_t)$ and $\tilde u_t \in \cR(\Delta_t)$ for all $t \geq 0$.

Let $x \in \cR(\Lambda^c)'$. 
We want to show that $x \in \cR(\Lambda_\varepsilon)$.
We first observe that $y_t \coloneqq \tilde u^*_t uxu^* \tilde u_t \in \cR(\Delta_t)$ 
and that $y_t \to x$ in norm. 
Indeed, since $x \in \cR(\Lambda^c)'$, we have that $uxu^* \in \cR(\Delta_t)$ and thus $y_t \in \cR(\Delta_t)$.
Moreover $y_t \to x$ in norm, since $\tilde{u}_t \to u$ in norm.

Now, let $F_t \coloneqq (\Delta_t \setminus \Lambda_\varepsilon) \cap \Gamma$. 
Since $\varepsilon' + \delta < \varepsilon$, the set  $F_t$ is finite for all $t$.
We claim that $E_{F_t}(y_t) \in  \cR(\Lambda_\varepsilon) \cap \cR(F_t^c)$ for all $t$ and that $E_{F_t}(y_t) \to x$ in norm.
Since $\Lambda \subset \Lambda_\varepsilon$, we have that $F_t \subset \Lambda^c$, so that 
$x \in \cR(\Lambda^c)' \subset \cR(F_t)' = \cR(F_t^c)$, where we used that Haag duality holds for any finite region because the associated factors have type I.
In particular, we have that $E_{F_t}(x) = x$. 
On the other hand, since $y_t \in \cR(\Delta_t)$, $\Delta_t \cap \Gamma \subset (\Lambda_\varepsilon \cap \Gamma) \sqcup F_t$, and $F_t$ is finite, we have that $\cR(\Delta_t) \subset \cR(\Lambda_\varepsilon) \vee \cR(F_t) \cong \cR(\Lambda_\varepsilon) \otimes \cR(F_t)$. Since $E_{F_t}(ab) = \varphi_F(b) a$ for $a \in \cR(\Lambda_\varepsilon), b \in \cR(F_t)$, it follows that $E_{F_t}(y_t) \in \cR(\Lambda_\varepsilon)$. 
Hence 
\begin{equation}
\|x - E_{F_t}(y_t)\|
\leq
\|x - y_t\|
\to 0
\qquad
\text{as}
\qquad
t \to \infty.
\end{equation}
The desired result follows since $\cR(\Lambda_\varepsilon)$ is closed in norm.
\end{proof}

In order to prove the main theorem, we need some preparation. 
The following Lemma is a well-known simple consequence of the Hahn--Banach theorem\footnote{As we are working with separable Banach spaces (the preduals), the Axiom of Choice is not needed for this.}, and is implicitly contained in \cite{haagerup_effros-marechal_1998,haagerup_effros-marechal_2000}.

\begin{lem}
\label[lemma]{lem:proper-subalgebra}
    Let $N\subset M$ be an inclusion of von Neumann algebras on a separable Hilbert space $\cH$.
    Then if $N\ne M$, there is a normal self-adjoint functional $\phi$ on $B(\cH)$ such that $\norm{\phi|_N}\ne \norm{\phi|_M}$.
\end{lem}

\begin{lem}
\label[lemma]{lem:all-but-countably-many-t}
    Let $I\subset \bbR$ be an open interval, let $\cH$ be a separable Hilbert space, and let $(M_t)$ be a non-decreasing family of von Neumann algberas, i.e., $t<s \implies M_t\subseteq M_s$.
    Then
    \begin{equation}
    \label{eq:all-but-countably-many-t}
        M_t = \bigcap_{s>t} M_s
    \end{equation}
    holds for all but countably many $t\in I$.
\end{lem}

\begin{proof}
    For a normal self-adjoint linear functional  $\phi$ on $B(\cH)$ , note that $N\subset M$ implies $\norm{ \phi|_N} \le \norm{\phi|_M}$. 
    Thus, with $\| \phi \| \leq 1$, it follows that $f_\phi(t)\coloneqq \norm{\phi|_{M_t}}$ is a non-decreasing function $I \to [0,1]$.
    By separability, there is a norm-dense sequence $(\phi_k)$ of normal self-adjoint linear functionals on $B(\cH)$ with norm at most $1$.
    By \cref{lem:proper-subalgebra} and continuity of $\phi\mapsto \norm{\phi|_X}$ for a von Neumann algebra $X$, an inclusion $N\subseteq M$ is an equality if and only if $\norm{\phi_n|_M}=\norm{\phi_n|_N}$ for all $n\in\bbN$. 
    If $t\in I$ is such that \eqref{eq:all-but-countably-many-t} does not hold, then, for some $n$, we have
    \begin{equation}
        f_{\phi_n}(t) = \norm{\phi_n|_{M_t}} < \norm{\phi_n|_{\bigcap_{s>t} M_s}} \le \norm{\phi_n|_{M_s}} = f_{\phi_n}(s)\qquad \text{for all } s>t.
    \end{equation}
    Hence, the non-decreasing function $f_{\phi_n}$ jumps at $t$.
    We have shown that for each $t$ where \eqref{eq:all-but-countably-many-t} fails, at least one of the $f_{\phi_n}$ jumps.
    We define the non-decreasing function
    \begin{equation*}
        f(t) \coloneqq \sum_{n=1}^\infty 2^{-n} f_{\phi_n}(t)\colon I \to [0,1].
    \end{equation*}
    This function jumps at $t\in I$ if and only if at least one of the $f_{\phi_n}$ jumps.
    Hence, the above shows that $f$ jumps whenever \eqref{eq:all-but-countably-many-t} is violated. 
    However, as a non-decreasing function $I\to [0,1]$, it can at most jump countably often.\footnote{Indeed, each jump contains a rational number, and by monotonicity no rational number can be contained in multiple jumps. Therefore, uncountably many jumps would imply uncountably many rational numbers. }
\end{proof}

\begin{thm}
\label[theorem]{thm:CharacterizingAHD}
The following are equivalent:
\begin{enumerate}
\item 
\label{AHD:AHD}
Approximate Haag duality holds.

\item 
\label{AHD:SI}
For every cone $\Lambda$ and $\varepsilon > 0$, we have $\cR(\Lambda^c)' \subseteq \cR(\Lambda_\varepsilon)$.

\item 
\label{AHD:SI-ClosedCones}
For every cone $\Lambda$ and $\varepsilon > 0$, we have $\cR(\overline{\Lambda}^c)' \subseteq \cR(\overline{\Lambda_\varepsilon})$, where the bar denotes closure in $\mathbb{R}^2$.

\item 
\label{AHD:SI-Intersection}
For every cone $\Lambda$, we have $\cR\big(\overline{\Lambda}^c\big)' = \bigcap_{\varepsilon > 0} \cR(\overline{\Lambda_\varepsilon})$.

\item
\label{AHD:GenericHD}
For every apex $p$ and direction $v$, strict Haag duality holds for all but at most countably many cones with apex $p$ and direction $v$.

\item 
\label{AHD:StrictHDExistence}
For any cones $\Lambda, \Delta$ such that $\Lambda_\varepsilon \subseteq \Delta$ for some $\varepsilon > 0$, there exists a cone $\Lambda \subseteq \widehat{\Lambda} \subseteq \Delta$ such that $\cR(\widehat{\Lambda}^c)' = \cR(\widehat{\Lambda}).$
\end{enumerate}
\end{thm}

\begin{proof}
We have that \cref{AHD:AHD} $\Rightarrow$ \cref{AHD:SI} by \cref{lem:AHD=SI}, and \cref{AHD:SI} $\Rightarrow$ \cref{AHD:AHD} is immediate from the definition of approximate Haag duality.
We now show \cref{AHD:SI} $\Leftrightarrow$ \cref{AHD:SI-ClosedCones}. 
If $\Lambda$ is a cone and $\varepsilon>0$, then $\Delta \coloneqq \overline{\Lambda_\varepsilon}^c$ is also a cone and fulfills $\Delta^c = \overline{\Lambda_\varepsilon}$ as well as $\Delta_\varepsilon = \overline{\Lambda}^c$.
Now take the commutant in \cref{AHD:SI} to get $\cR(\Lambda_\varepsilon)' \subseteq \cR(\Lambda^c)$ and apply it to $\Delta$:
\begin{align}
    \cR(\overline{\Lambda}^c)' = \cR(\Delta_\varepsilon)'  \subseteq \cR({\Delta}^c) = \cR(\overline{\Lambda_\varepsilon}).
\end{align}
For the converse direction, observe that $\overline{\Delta_\varepsilon} = \Lambda^c$ and $\overline{\Delta}^c = \Lambda_\varepsilon$, and  
apply $\cR(\overline{\Lambda_\varepsilon})' \subseteq \cR(\overline{\Lambda}^c)$ to $\Delta$.

We next show that \cref{AHD:SI-ClosedCones} $\Leftrightarrow$ \cref{AHD:SI-Intersection}. 
Observe that \cref{AHD:SI-ClosedCones} implies that $\cR\big(\overline{\Lambda}^c\big)' \subseteq \bigcap_{\varepsilon > 0} \cR(\overline{\Lambda_\varepsilon})$.
It therefore suffices to show that $\bigcap_{\varepsilon > 0} \cR(\overline{\Lambda_\varepsilon}) \subseteq \cR\big(\overline{\Lambda}^c\big)'$. 
Let $x \in \bigcap_{\varepsilon > 0} \cR(\overline{\Lambda_\varepsilon})$.
It suffices to show that $[x, \pi(y)] = 0$ for all $y \in \fA\big(\overline{\Lambda}^c\big)_{\loc}$. 
Let $y \in \fA\big(\overline{\Lambda}^c\big)_{\loc}$. 
Since $\overline{\Lambda} = \bigcap_{\varepsilon > 0} \overline{\Lambda_\varepsilon}$ and $\supp(y) \subset \overline{\Lambda}^c \cap \Gamma$ is finite, there exists $\varepsilon > 0$ such that $\supp(y) \subset \overline{\Lambda_\varepsilon}^c$. 
Thus $[x, \pi(y)] = 0$ since $x \in \cR(\overline{\Lambda_\varepsilon})$, so $x \in \cR\big(\overline{\Lambda}^c\big)'$ as desired.
The other implication is trivial.

We now show \cref{AHD:SI} $\Rightarrow$ \cref{AHD:GenericHD}.
Fix an apex $p$ and a direction $v$. 
For $t \in (0, 2\pi)$, let $\Lambda_t$ denote the cone with apex $p$ and direction $v$ with $\arg \Lambda = t$. 
We set $M_t \coloneqq \cR(\Lambda_t)$ and $N_t \coloneqq \cR(\Lambda_t^c)'$.
Note that $M_t \subseteq N_t \subset B(\cH)$.
If \cref{AHD:SI} holds, then $N_t \subseteq M_s$ whenever $t < s$. 
This gives
\begin{equation*}
    M_t \subseteq N_t \subseteq \bigcap_{s>t} M_s.
\end{equation*}
Hence, by \cref{lem:all-but-countably-many-t}, we have that $M_t = N_t$ for all but countably many $t$, so \cref{AHD:GenericHD} holds.

Next, we show \cref{AHD:GenericHD} $\Rightarrow$ \cref{AHD:StrictHDExistence}.
Suppose $\Lambda, \Delta$ are cones such that $\Lambda_\varepsilon \subseteq \Delta$ for some $\varepsilon > 0$. 
Then there exist uncountably many cones $\widehat{\Lambda}$ with $\Lambda \subseteq \widehat{\Lambda} \subseteq \Lambda_\varepsilon \subseteq \Delta$.
Note that every such cone $\widehat{\Lambda}$ has the same apex and direction as $\Lambda$ (and $\Lambda_\varepsilon$).
By \cref{AHD:GenericHD}, there exist at most countably many cones with this apex and this direction that violate Haag duality. 
Hence at least one of these cones $\widehat{\Lambda}$ must satisfy that $\cR(\widehat{\Lambda}^c)' = \cR(\widehat{\Lambda})$.

Finally, we show \cref{AHD:StrictHDExistence} $\Rightarrow$ \cref{AHD:SI}. 
Let $\Lambda$ be a cone, and let $\varepsilon > 0$. 

Then by \cref{AHD:StrictHDExistence}, there exists a cone $\Lambda \subseteq \widehat{\Lambda} \subseteq \Lambda_\varepsilon$ with $\cR(\widehat \Lambda^c)' = \cR(\widehat{\Lambda})$. 
We thus have that 
\begin{equation}
\cR(\Lambda^c)'
\subseteq
\cR(\widehat \Lambda^c)'
=
\cR(\widehat{\Lambda})
\subseteq
\cR(\Lambda_\varepsilon),
\end{equation}
as desired.
\end{proof}

\begin{rem}[Relative Haag duality]
For a mixed state, the algebra $\mathcal M\coloneqq \pi(\fA)''$ does not consist of all bounded operators on the GNS Hilbert space $\cH$.
The appropriate analogue of Haag duality is then \emph{relative Haag duality}, asserting that the relative commutant $\cR(\Lambda)'\cap \cM$ equals $\cR(\Lambda^c)$.
There is also a corresponding notion of relative approximate Haag duality that generalizes approximate Haag duality \cite{MR4983796}. 
Relative approximate Haag duality differs from approximate Haag duality in that commutants are replaced by relative commutants.
The proof of \cref{lem:AHD=SI} shows that relative approximate Haag duality implies the following condition: 
For every cone $\Lambda$, we have $\cR(\Lambda^c)' \cap \mathcal M \subseteq \cR(\Lambda_\varepsilon)$ for all $\varepsilon > 0$.
Hence there is an analogous version of \cref{thm:CharacterizingAHD} for relative approximate Haag duality.
\end{rem}

We now discuss a few ways in which our new characterization of approximate Haag duality can simplify or otherwise improve prior results in the literature. 

\begin{rem}
Given the new characterization of approximate Haag duality, the tensor product and braiding of superselection sectors in this context simplifies dramatically. 
The primary approach used for computing the tensor product and braiding is the auxiliary algebra. 
To allow for widenings of cones, we use the definition for the auxiliary algebra presented in \cite{MR4362722, 2511.08382}. 
Specifically, we let $\scrC$ denote the set of all cones. 
We define for a fixed $\Lambda_a \in \scrC$ the set 
\begin{equation}
\scrC^{\Lambda_a}
\coloneqq
\{\Lambda \in \scrC : \partial_\infty \Lambda \subset (\partial_\infty \Lambda_a)^c\}.
\end{equation}
Recall that $\partial_\infty\Lambda$ is the closed limiting interval formed by the bounding rays of $\Lambda$. 
We define the \emph{auxiliary algebra} to be
\begin{equation}
\fA^{\Lambda_a}
\coloneqq
\overline{\bigcup_{\Lambda \in \scrC^{\Lambda_a}} \cR(\Lambda)}.
\end{equation}
Observe that for all $\Lambda \in \scrC^{\Lambda_a}$, we have $\Lambda_\varepsilon \in \scrC^{\Lambda_a}$.
Hence \cref{thm:CharacterizingAHD} implies that $\cR(\Lambda^c)' \subset \fA^{\Lambda_a}$ for all $\Lambda \in \scrC^{\Lambda_a}$. 
We can therefore adapt the standard argument (see \cite[Lem.~4.1]{MR660538}) to show that any superselection sector localized in a cone $\Lambda \in \scrC^{\Lambda_a}$ can be extended uniquely to a locally normal endomorphism of $\fA^{\Lambda_a}$.\footnote{We say that an endomorphism of $\fA^{\Lambda_a}$ is \emph{locally normal} if it is normal on $\cR(\Lambda)$ for each $\Lambda \in \scrC^{\Lambda_a}$ \cite[Def.~3.17]{2511.08382}.}
Hence the tensor product and braiding of superselection sectors in the approximate Haag duality setting can be defined just as in the strict Haag duality setting, with one modification: when disjoint cones are taken in the construction of the braiding, the two disjoint cones should not have parallel bounding rays. 
(This last point is to ensure that there exist widenings of the cones that are still disjoint.)

There is an equivalent construction of the braided tensor category using a net of von Neumann algebras over a poset as input \cite{MR4927814, 2609.20725}.
The approach in \cite{MR4927814} was also worked out in the context of bounded spread Haag duality, which is invariant under finite depth quantum circuits but not known to be invariant under more general spectral flow \cite{MR2885611}.
The work in \cite{MR4927814, 2609.20725} can likely be adapted to the case of approximate Haag duality similarly to how it was adapted to the bounded spread setting. 
Alternatively, since generic cones satisfy strict Haag duality, one can simply restrict to the poset of cones satisfying strict Haag duality. 
This poset will still satisfy the geometric axioms used in \cite{MR4927814, 2609.20725}, so all of the arguments still hold. 
Similarly, the C*-prefactorization algebra approach used in \cite{MR4998903} still holds when restricting to the poset of cones satisfying strict Haag duality. 
\end{rem}

\begin{rem}
We say that $\pi_0$ satisfies the \emph{approximate split property} 
if there is a global constant $d \geq 0$ such that for every pair of cones $\Lambda_1 \subseteq \Lambda_2$ satisfying that $\partial_\infty\Lambda_1 \subseteq (\partial_\infty\Lambda_2)^\circ$ and $\operatorname{dist}(\Lambda_1, \Lambda_2^c) > d$, there exists a type I factor $\cN$ satisfying that 
\begin{equation}
\cR(\Lambda_1) \subset \cN \subset \cR(\Lambda_2).
\end{equation}
In \cite{2511.08382}, it is shown that the approximate split property is satisfied if \cref{AHD:SI} of \cref{thm:CharacterizingAHD} holds and there exists $d > 0$ such that $I(A:C) = 0$ whenever $\operatorname{dist}(A, C) > d$. 
Hence approximate Haag duality and the vanishing conditional mutual information property together imply the approximate split property.

We also remark that the mutual information assumption used in \cite{2511.08382} can be weakened considerably. 
Indeed, it suffices to assume that for every pair of cones $\Lambda_1 \subseteq \Lambda_2$ satisfying that $\partial_\infty\Lambda_1 \subseteq (\partial_\infty\Lambda_2)^\circ$ and $\operatorname{dist}(\Lambda_1, \Lambda_2^c) > d$, we have that $I(\Lambda_1 : \Lambda_2^c) < \infty$, where 
\begin{equation}
I(\Lambda_1 : \Lambda_2^c) 
\coloneqq 
\sup \set{I(A: C)}{A \subset \Lambda_1 \text{ finite}, \ C \subset \Lambda_2^c \text{ finite}}.\footnote{This formula agrees with the more general formula in terms of the quantum relative entropy \cite{Araki1977RelativeEntropyII,ohya_quantum_1993} by the exhaustion continuity property of the relative entropy \cite[Cor.~5.12]{ohya_quantum_1993}.}
\end{equation}
Indeed, if $I(\Lambda_1 : \Lambda_2^c) < \infty$, then $\omega|_{\fA(\Lambda_1 \cup \Lambda_2^c)}$ is a normal state on the von Neumann algebra generated by $\fA(\Lambda_1 \cup \Lambda_2^c)$ in the GNS representation of $\omega|_{\fA(\Lambda_1)} \otimes \omega|_{\fA(\Lambda_2^c)}$ \cite{Araki1977RelativeEntropyII}. 
Since $\omega|_{\fA(\Lambda_1)}$ and $\omega|_{\fA(\Lambda_2^c)}$ are factor states, it follows by \cite[Prop.~10.3.14]{MR1468230} that $\omega|_{\fA(\Lambda_1 \cup \Lambda_2^c)}$ and $\omega|_{\fA(\Lambda_1)} \otimes \omega|_{\fA(\Lambda_2^c)}$ are quasi-equivalent. 
In particular, we obtain that 
\begin{equation}
\cR(\Lambda_1) \vee \cR(\Lambda_2^c)
=
\cR(\Lambda_1 \cup \Lambda_2^c)
\cong
\cR(\Lambda_1) \overline{\otimes} \cR(\Lambda_2^c).
\end{equation}
Hence the approximate split property follows by the proof of \cite[Thm.~3.31]{2511.08382}.
\end{rem}

\subsection{Approximate uniqueness of purifications}

\newcommand{\eps}{\varepsilon}
Recall that Haag duality is equivalent to the uniqueness of purifications~\cite{MR5026085}.
In the following we show that this can be combined with our reformulation of approximate Haag duality to  prove that \emph{approximate} Haag duality is equivalent  to an \emph{approximate} version of uniqueness of purifications.

\begin{prop}
\label[proposition]{prop:AUoP}
    Approximate Haag duality is equivalent to the following operational statement:
    If $\xi,\eta \in \cH$ are unit vectors and $\Lambda$ is a cone such that 
    \begin{equation}\label{eq:equal-marginal}
        \langle\xi,x\xi\rangle=\langle\eta, x\eta\rangle, \qquad x\in \cR(\Lambda^c),
    \end{equation}
    then, for every $\eps>0$, there exists a unitary $u_\eps$ such that
    \begin{equation}\label{eq:UoP}
        |\langle\xi, u_\eps\eta\rangle|>1-\eps, \qquad u_\eps\in \cR(\Lambda_\eps).
    \end{equation}
\end{prop}

We remark that as in \cite[p.~3 \& Footnote 73]{MR5026085}, Kaplansky's density theorem implies that we can restrict both \cref{eq:equal-marginal,eq:UoP} to finite-support operators if desired (see also \cite[Lem.~2.4]{van_luijk_entanglement_2025} and \cite[Thm.~2]{van_luijk_large-scale_2025}).

\begin{proof}
Suppose that AHD holds and that $\xi,\eta,\Lambda$ satisfy \eqref{eq:equal-marginal}.
Then the same is true if we replace $\Lambda$ by $\Lambda_{\delta}$.
Since AHD holds, it follows from \cref{thm:CharacterizingAHD} that there exists a sequence $\delta_n$ with $\delta_n \to 0$ such that the cones $\Lambda_{\delta_n}$ satisfy Haag duality. By \cite{MR5026085}, there exist unitaries $u_{n,m}$ in $\cR(\Lambda_{\delta_n})$ such that $|\langle\xi,u_{n,m}\eta\rangle| \to 1$ as $m\to\infty$. 
Picking $m,n$ suitably adapted to $\eps$ proves \eqref{eq:UoP}.

For the converse, we adapt an argument from \cite{MR5026085}.
Fix an arbitrary unit vector $\xi\in\cH$. 
Now for any unitary $u \in \cR(\Lambda^c)' \eqqcolon \widehat{\cR}(\Lambda)$, the vectors $\xi$ and $u\xi$ have the same $\cR(\Lambda^c)$-marginal.
Therefore, by assumption, we can find a sequence of unitaries $u_n \in \cR(\Lambda_{1/n})$ so that $|\langle u_n \xi,  u\xi\rangle| \to 1$.
Adjusting phases of the $u_n$, we get $u_n\xi\to u\xi$.
Since, for every $\eps>0$, $\cR(\Lambda_{1/n})$ is eventually contained in $\cR(\Lambda_\eps)$, this shows $u\xi$ is in the closure of $\cR(\Lambda_\eps)\xi$ for every $\eps>0$.
Given that the unitary $u \in \widehat\cR(\Lambda)$ was arbitrary, we have $\Span U\!\left(\widehat{\cR}(\Lambda)\right)\xi  \subseteq \overline{\cR(\Lambda_\eps)\xi }$.
Thus, using that a von Neumann algebra is linearly spanned by its unitary group, we find
\begin{equation}
    \overline{\widehat{\cR}(\Lambda)\xi} 
    \subseteq \overline{\cR(\Lambda_\eps)\xi }.
\end{equation}
By Lemma~\ref{lem:inclusion-lemma} below, this shows the claim.
\end{proof}

\begin{lem}\label{lem:inclusion-lemma}
    Let $M,N$ be von Neumann algebras on a Hilbert space $\cH$.
    Then 
    \begin{equation}
        \overline{N\xi} \subseteq \overline{M\xi} \quad \forall \xi\in\cH 
        \qquad \iff \qquad
        N\subseteq M.
    \end{equation}
\end{lem}
\begin{proof}
    We only need to show the forward implication.
    Recall that the projections in a von Neumann algebra $A \subseteq B(\mathcal{H})$ are exactly those projections in $B(\mathcal{H})$ whose range is a closed $A'$-invariant subspace.
    If $\mathcal K\subset \cH$ is a closed subspace, then its $N$-invariant subspace is contained in its $M$-cyclic subspace:
    \begin{equation}
        \overline{N\mathcal K} = \bigvee_{\xi\in\mathcal K} \overline{N\xi} \subseteq \bigvee_{\xi\in\mathcal K} \overline{M\xi} = \overline{M\mathcal K}
    \end{equation}
    Therefore, every $M$-invariant subspace is also $N$-invariant.
    In terms of projections, this means that every projection in $M'$ is a projection in $N'$.
    Therefore, $M'\subseteq N'$ or, equivalently,  $N\subseteq M$.
\end{proof}

\begin{rem}
The argument in \cite{2609.01267} showing that non-abelian anyon states violate uniqueness of purifications can be adapted to show that the condition in \cref{prop:AUoP} is also violated. 
Hence this condition can be used to give a physical argument for the violation of approximate Haag duality for these states.
Similarly, one can show that a two-cone version of this condition is violated for two-cone regions in models hosting anyons via the argument in \cite{MR5026085}.
\end{rem}

\section{Failure of Haag duality in examples}

We discuss examples where approximate Haag duality holds, but exact Haag duality fails for some cones.

\subsection{The cluster state}
\label{sec:ClusterState}

We begin by writing down the cluster state in two spatial dimensions \cite{PhysRevLett.86.5188}.
We associate $\bbC^2$ to each vertex in a 2-dimensional square lattice $\Gamma$.
We view $\Gamma$ as a graph where the edges connect adjacent lattice points, and let $\fA$ denote the corresponding quasi-local algebra. 
Consider the product state $\omega_0$ satisfying $\omega_0(x) = \bigotimes_{v \in \supp(x)} \bra{+}x\ket{+}_v$ for $x \in \fA_{\loc}$, where $\ket{+}$ denotes the $+1$-eigenstate for Pauli $X$.
For each edge $e$ in $\Gamma$, we let $\sC Z_e$ denote the controlled-$Z$ operator acting on the pair of qubits at the endpoints of $e$. 
Then $[\sC Z_{e_1}, \sC Z_{e_2}] = 0$ for any two edges $e_1, e_2$.
Now let $\alpha_c \colon \fA \to \fA$ be the automorphism defined by 
\begin{equation}
\alpha_c(x)
\coloneqq
\left(\prod \sC Z_e\right) x \left(\prod \sC Z_e^*\right),
\qquad\qquad
x\in \fA_{\loc},
\end{equation}
and define $\omega_c \coloneqq \omega_0 \circ \alpha_c$. Note that $\alpha_c^2 = \id$.
The cluster state $\omega_c$ is the unique state satisfying $\omega_c(K_v) = 1$ for all $v \in \Gamma$, where 
\begin{equation}
K_v
\coloneqq \alpha_c(X_v) =
X_v \otimes \left( \bigotimes_{w \sim v} Z_w\right).
\end{equation}
Here $X_v,Z_v$ denote Pauli $X$ and Pauli $Z$ operators at lattice site $v$, respectively,
and we write $w \sim v$ to denote that $w$ is adjacent to $v$. 

We let $(\pi_0, \cH, \Omega)$ denote a GNS representation for $\omega_0$ and set $\pi_c \coloneqq \pi_0 \circ \alpha_c$.
Then $(\pi_c, \cH, \Omega)$ is a GNS representation for $\omega_c$ and we write $\cR_c(\Lambda) \coloneqq \pi_c(\fA(\Lambda))''$ for $\Lambda \subseteq \Gamma$. 
Observe that $\omega_c$ satisfies approximate Haag duality for all cones by~\cite[Prop. 1.3]{MR4362722} since $\omega_0$ is a product state (and thus satisfies strict Haag duality for all regions) and $\alpha_c$ is a \emph{finite-depth quantum circuit}, meaning that $\alpha_c$ is a composition $\alpha_c = \alpha_n \circ\cdots \circ \alpha_1$ of finitely many automorphisms $\alpha_k$ of $\fA$, each of which consists of a product of local unitary gates whose supports are disjoint and each contained in a ball of a radius $R$ (with $R$ arbitrary but uniform for all the gates).
The primary goal for this subsection is to prove the following theorem. 

\begin{thm}
\label{thm:slopehd}
Let $\Lambda$ be a cone. 
Then $\cR_c(\Lambda^c)' = \cR_c(\Lambda)$ if and only if none of the bounding rays of $\Lambda$ have slope $\pm 1$.
\end{thm}

In \cref{sec:ClusterStateHD-GenericCones}, we show the ``only if" direction for this theorem, and in \cref{sec:ClusterStateHDFailure}, we show the forward direction. 
We also show in \cref{sec:ClusterStateHDFailure} that for every state in the SSPT phase, Haag duality is violated for cones with a bounding ray having slope $\pm1$.

\subsubsection{Haag duality for generic cones}
\label{sec:ClusterStateHD-GenericCones}

In this section, we show that Haag duality is satisfied for a cone $\Lambda$ that does not have a bounding ray with slope $\pm 1$.
We let $\Gamma_{\partial \Lambda}$ denote the subgraph of $\Gamma$ given by the edges that have one endpoint in $\Lambda$ and one in $\Lambda^c$ and their adjacent vertices. 
We also let $\Gamma_\Lambda$ (resp.\ $\Gamma_{\Lambda^c}$) denote the subgraph of $\Gamma$ given by all of the edges with both endpoints contained in $\Lambda$ (resp.\ $\Lambda^c$) and their adjacent vertices.
For $\Upsilon = \Lambda, \Lambda^c, \partial \Lambda$, we define $\alpha_c^{\Upsilon}$ by 
\begin{equation}
\alpha_c^{\Upsilon}(x)
\coloneqq
\left(\prod_{e \in \Gamma_\Upsilon} \sC Z_e\right) x \left(\prod_{e \in \Gamma_\Upsilon} \sC Z_e^*\right),
\qquad\qquad
x\in \fA_{\loc},
\end{equation}
Observe that $\alpha_c = \alpha_c^{\partial \Lambda} \circ (\alpha_c^{\Lambda} \otimes \alpha_c^{\Lambda^c})$. 
We set $\omega_{\partial \Lambda} \coloneqq \omega_0 \circ \alpha_c^{\partial \Lambda}$ and $\pi_{\partial \Lambda} \coloneqq \pi_0 \circ \alpha_c^{\partial \Lambda}$. 
Note that $(\pi_{\partial \Lambda}, \cH, \Omega)$ is a GNS representation for $\omega_{\partial \Lambda}$. 

The key observation we will use is that $\pi_{\partial \Lambda}(\fA(\Lambda^c))' = \pi_{\partial \Lambda}(\fA(\Lambda))''$.
From this it will follow quickly that $\cR_c(\Lambda^c)' = \cR_c(\Lambda)$. 
Since $\Lambda$ does not have a bounding ray with slope $\pm1$, the connected components of $\Gamma_{\partial \Lambda}$ are all finite.\footnote{Suppose that $\Gamma_{\partial \Lambda}$ has an infinite connected component and describe the bounding ray by a line $y = mx + c$ with $x\geq x_0$.
The bounding ray must alternately cross horizontal and vertical edges. 
But $|m|\neq 1$ implies that the difference in crossed edges for a given $x$-range $\Delta x$ grows without bound as $\Delta x \to \infty$.} 
The following lemma therefore applies to $\pi_{\partial \Lambda}$. 

\begin{lem}
\label[lemma]{lem:GeneralProductStateHD}
Suppose $\alpha \colon \fA \to \fA$ has the form $\alpha(x) = \left( \bigotimes u_k \right) x \left( \bigotimes u_k^* \right)$ for $x \in \fA_{\loc}$, where $\{u_k\}$ is a (possibly infinite) collection of local unitaries with disjoint supports. 
Let $\pi \coloneqq \pi_0 \circ \alpha$. 
Then for any cone $\Delta$, we have $\pi(\fA(\Delta^c))' = \pi(\fA(\Delta))''$. 
\end{lem}

\begin{proof}
Let $\Delta$ be a cone. 
We show that the entropic characterization of Haag duality given in \cite{2609.13550} is satisfied. 
Specifically, we set $v_0$ to be the apex of $\Delta$, and for $0 < r < R$, we set 
\begin{equation}
D_r
\coloneqq
\set{v \in \Gamma}{|v - v_0|< r},
\qquad\qquad
A_{r,R}
\coloneqq
\set{v \in \Delta \cap \Gamma}{r < |v - v_0| < R}.
\end{equation}
By \cite[Thm.~2.1]{2609.13550}, it suffices to show that 
\begin{equation}
\lim_{R \to \infty} I(\cR(D_r) : \cR(D_R^c) \,|\,\cR(A_{r, R})) = 0
\qquad\qquad
\forall r > 0.
\end{equation}
Let $r > 0$. 
We let $\omega \coloneqq \omega_0 \circ \alpha$, so that $(\pi, \cH, \Omega)$ is a GNS representation for $\omega$.
Since $\alpha(x) = \left(\bigotimes u_k \right)x \left(\bigotimes u_k^* \right)$ and $\pi_0$ is the GNS representation for a product state, for a sufficiently large value of $R$, there exists a simply connected region $D \subset \bbR^2$ such that $D_r \subset D \cap \Gamma \subset D_R$ and $\omega = \omega_{D \cap \Gamma} \otimes \omega_{D^c \cap \Gamma}$.\footnote{Specifically, one considers the set $D_\Gamma$ that is the union of the supports of all unitaries $u_k$ whose support intersects $D_r$.
Without loss of generality, we may assume that the support of each unitary $u_k$ is of the form $B_k \cap \Gamma$ for some simply connected region $B_k \subset \bbR^2$. 
We then have that $D_\Gamma = D \cap \Gamma$ for some bounded simply connected region $D \subset \bbR^2$.}
The desired result then follows by restricting $\omega$ to $D_r \cup A_{r, R} \cup D_R^c$. 
\end{proof}

We can now prove one implication of the theorem.
\begin{prop}
Let $\Lambda$ be a cone that does not have a bounding ray with slope $\pm 1$. 
Then $\cR_c(\Lambda^c)' = \cR_c(\Lambda)$.
\end{prop}

\begin{proof}
We first show that $\pi_{\partial \Lambda}(\fA(\Lambda^c))' = \pi_{\partial \Lambda}(\fA(\Lambda))''$. 
Since $\Lambda$ does not have a bounding ray with slope $\pm 1$, the connected components of $\Gamma_{\partial \Lambda}$ are all finite. 
Let $\{(\Gamma_{\partial \Lambda})_k\}$ denote the connected components of $\Gamma_{\partial \Lambda}$, and let $u_k \coloneqq \prod_{e \in (\Gamma_{\partial \Lambda})_k} \sC Z_e$. 
Then $\{u_k\}$ is a collection of local unitaries with disjoint supports, and $\alpha^{\partial \Lambda}_c (x) = \left( \bigotimes u_k \right) x \left( \bigotimes u_k^* \right)$ for $x \in \fA_{\loc}$.
Hence by \cref{lem:GeneralProductStateHD}, we have that $\pi_{\partial \Lambda}(\fA(\Lambda^c))' = \pi_{\partial \Lambda}(\fA(\Lambda))''$. 

Now, $\pi_c = \pi_{\partial \Lambda} \circ (\alpha_c^{\Lambda} \otimes \alpha_c^{\Lambda^c})$, and $\alpha_c^{\Lambda},\alpha_c^{\Lambda^c}$ are automorphisms of $\fA(\Lambda), \fA(\Lambda^c)$ respectively.
Hence $\pi_c(\fA(\Lambda)) = \pi_{\partial \Lambda}(\fA(\Lambda))$ and $\pi_c(\fA(\Lambda^c)) = \pi_{\partial \Lambda}(\fA(\Lambda^c))$, so $\cR_c(\Lambda^c)' = \cR_c(\Lambda)$ as desired.
\end{proof}

\subsubsection{Failure of Haag duality for diagonal bounding rays}
\label{sec:ClusterStateHDFailure}

\begin{figure}
    \centering
    \begin{tikzpicture}
    \foreach \n in {0, 1, 5, 6}
    {
    \foreach \m in {0, ..., 4}
    {
    \filldraw (\n, \m) circle (0.05cm);
    }
    }
    \foreach \n in {2, ..., 4}
    {
    \foreach \m in {0, ..., 4}
    {
    \ifnum \n = \numexpr \m + 1 \relax
    \filldraw[violet!70!white] (\n, \m) circle (0.075cm);
    \node[AroDarkGreen] at (\n - .25, \m) {$X$};
    \else
    \filldraw (\n, \m) circle (0.05cm);
    \fi
    }
    }
    \node[AroDarkGreen] at (.75, 1) {$Z$};
    \node[AroDarkGreen] at (1.75, 0) {$Z$};
    \node[AroDarkGreen] at (4.75, 3) {$Z$};
    \node[AroDarkGreen] at (3.75, 4) {$Z$};
    \node[violet!70!white] at (3.4, 2.4) {$\gamma$};
    \end{tikzpicture}
    \caption{A finite diagonal path $\gamma$ (purple vertices, enlarged for clarity) and the associated stabilizer operator $K_\gamma$ (indicated Pauli matrices).
    }
    \label{fig:FiniteDiagonalStabilizer}
\end{figure}
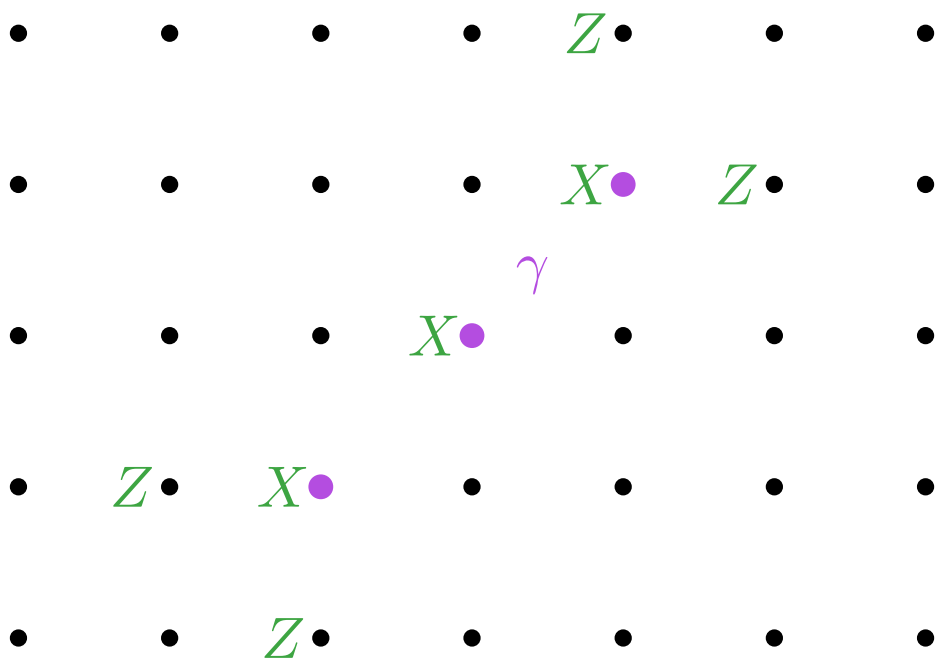

We now show that Haag duality is violated for cones $\Lambda$ that have a bounding ray with slope $\pm 1$. 
We first fix some notation. 
Let $\gamma$ denote a sequence of vertices in $\Gamma$ of the form $\gamma = \ell \cap \Gamma$, where $\ell$ is a line segment with slope $\pm 1$. 
We assume $\gamma \neq \emptyset$. 
We term such a $\gamma$ a \emph{finite diagonal path} (see \cref{fig:FiniteDiagonalStabilizer}).
We let $K_\gamma \coloneqq \prod_{v \in \gamma} K_v$. 
Note that for each $v \in \gamma$, we have that $K_\gamma$ acts as $X$ at the vertex $v$. 
Furthermore, for $w \notin \gamma$, we have that $K_\gamma$ acts as identity at $w$ unless $w$ is adjacent to exactly one vertex $v \in \gamma$, which must be one of the end vertices of $\gamma$. 
For these vertices $w$, we have that $K_\gamma$ acts as $Z$ (see \cref{fig:FiniteDiagonalStabilizer}). 
If $\xi$ is the union of disjoint finite diagonal paths $\gamma_n$, we set $K_\xi \coloneqq \prod K_{\gamma_n}$. 
Note that this formula agrees with our prior definition in the case where $\xi$ is itself a finite diagonal path. 
Furthermore, we have that $\omega_c(K_{\xi}) = 1$ for any $\xi$. 

We can also consider half-infinite and bi-infinite diagonal paths $\gamma$ by intersecting rays or lines with slope $\pm 1$ with $\Gamma$. 
In this case, we have the following lemma. 

\begin{lem}
\label{lem:string-operators}
Let $\gamma$ be a half-infinite or bi-infinite diagonal path, and let $(\gamma_n)$ be an increasing sequence of finite diagonal paths such that $\gamma = \bigcup \gamma_n$.
Then $\pi_c(K_{\gamma_n})$  converges in SOT to a self-adjoint unitary $K_\gamma \in B(\cH)$, 
and $K_\gamma \Omega = \Omega$. 
\end{lem}

\begin{proof}
First, observe that whenever $n > N$, we have $K_{\gamma_n} = K_{\gamma_N} K_{\gamma_n \setminus \gamma_N}$. 
Now, let $x \in \fA_{\loc}$. 
Then there exists $N \in \bbN$ such that for all $n > N$, $\supp(K_{\gamma_n \setminus \gamma_N}) \cap \supp(x) = \emptyset$. 
We then have that for all $n > N$ that 
\begin{equation}
\pi_c(K_{\gamma_n} x) \Omega
=
\pi_c(K_{\gamma_N} K_{\gamma_n \setminus \gamma_N} x) \Omega
=
\pi_c(K_{\gamma_N} x K_{\gamma_n \setminus \gamma_N}) \Omega
=
\pi_c(K_{\gamma_N} x) \Omega.
\end{equation}
Hence $\lim_{n\to\infty} \pi_c(K_{\gamma_n} x) \Omega$ exists and the map $\pi_c(x) \Omega \mapsto \lim_{n\to\infty} \pi_c(K_{\gamma_n} x) \Omega$ is a bounded linear map on $\pi_c(\fA_{\loc}) \Omega$. 
This map extends to a bounded linear map $K_\gamma$ on $\cH = \overline{\pi_c(\fA_{\loc}) \Omega}$. 
Since $(\pi_c(K_{\gamma_n}))$ is a bounded sequence, we have that $\pi_c(K_{\gamma_n}) \to K_\gamma$ in SOT.
Furthermore, since $\pi_c(K_{\gamma_n})\Omega = \Omega$ for all $n$, we have that $K_\gamma \Omega = \Omega$. 
To see that $K_\gamma$ is a self-adjoint unitary, observe that $\pi_c(K_{\gamma_n})^* = \pi_c(K_{\gamma_n})$.
Hence we have that $\pi_c(K_{\gamma_n})= \pi_c(K_{\gamma_n})^* \to K_\gamma$ in WOT. 
Since the map $a \mapsto a^*$ is WOT-continuous, we have that $K_\gamma = K_\gamma^*$. 
Since multiplication is jointly SOT-continuous on bounded sets, we have that $K_\gamma^2 = \mathds{1}$, so $K_\gamma$ is a self-adjoint unitary.
\end{proof}

We can now prove the other implication of Theorem~\ref{thm:slopehd}, which completes its proof.

\begin{prop}
\label[proposition]{prop:DiagonalCutViolationOfUoP}
Let $\Lambda$ be a cone that has a bounding ray with slope $\pm 1$. 
Then $\cR_c(\Lambda) \subsetneq \cR_c(\Lambda^c)'$. 
\end{prop}

\begin{proof}
We assume that $\arg(\Lambda) \leq \pi$; the other case can be proved by interchanging the roles of $\Lambda$ and $\Lambda^c$. 
By \cite{MR5026085}, the statement that $\cR_c(\Lambda) \subsetneq \cR_c(\Lambda^c)'$ is equivalent to a violation of uniqueness of purifications. 
Specifically, we must show that there exist  $\Psi, \Phi \in \cH$ with $\langle \Psi, a \Psi \rangle = \langle \Phi, a \Phi \rangle$ for all $a \in \cR_c(\Lambda^c)$, but such that one cannot find unitaries $u\in \cR_c(\Lambda)$ so that $u\Psi$ becomes arbitrarily close to $\Phi$.

We take a vertex $v_0 \in \Lambda^c \cap \Gamma$ that lies along the bounding ray of slope $\pm 1$. 
Specifically, we assume that there is a half-infinite diagonal path $\gamma \subset \Lambda \cap \Gamma$ along this bounding ray such that $v_0$ is the only vertex in $\Lambda^c$ on which $K_\gamma$ acts nontrivially (\cref{fig:UoPViolation}). 
We claim that taking $\Psi = \Omega$ and $\Phi = Z_{v_0}\Omega$ suffices. 
(For ease of notation, we identify $\pi_c(\fA)$ with $\fA$ throughout this proof.
This identification is justified since $\fA$ is a UHF algebra and hence simple.)

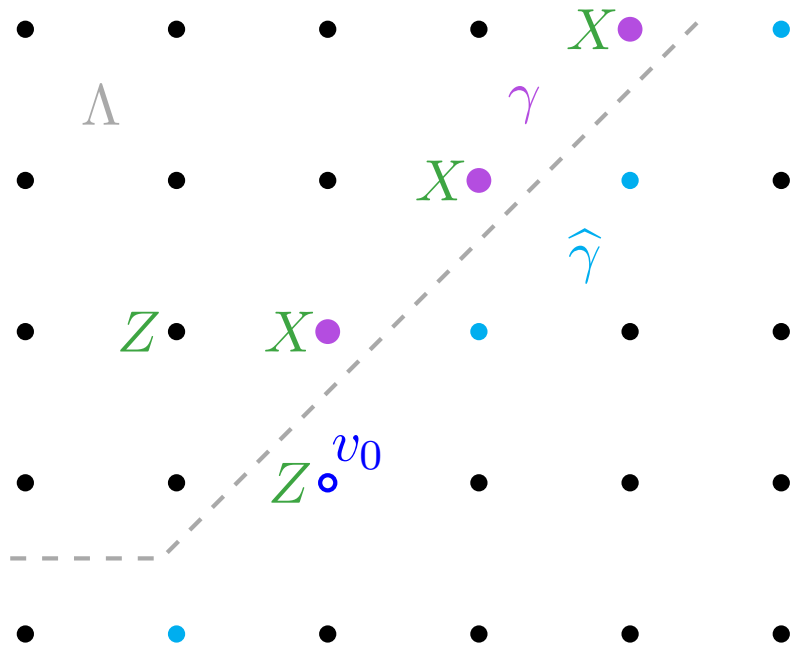
\begin{figure}
    \centering
    \begin{tikzpicture}
    \foreach \m in {0, ..., 4}
    {
    \filldraw (-1, \m) circle (0.05cm);
    }
    \foreach \n in {0, 4}
    {
    \foreach \m in {0, ..., 4}
    {
    \ifnum \n = \m
    \filldraw[cyan] (\n, \m) circle (.05cm);
    \else
    \filldraw (\n, \m) circle (.05cm);
    \fi    
    }
    }
    \foreach \n in {2, 3}
    {
    \foreach \m in {0, ..., 4}
    {
    \ifnum \n = \m
    \filldraw[cyan] (\n, \m) circle (.05cm);
    \else
    \ifnum \n = \numexpr \m - 1 \relax
    \filldraw[violet!70!white] (\n, \m) circle (0.075cm);
    \node[AroDarkGreen] at (\n - .25, \m) {$X$};
    \else
    \filldraw (\n, \m) circle (0.05cm);
    \fi
    \fi
    }
    }
    \foreach \m in {0, 3, 4}
    {
    \filldraw (1, \m) circle (0.05cm);
    }
    \draw[thick, blue] (1, 1) circle (0.05cm);
    \node[blue] at (1.2, 1.2) {$v_0$};
    \filldraw[violet!70!white] (1, 2) circle (0.075cm);
    \node[AroDarkGreen] at (.75, 2) {$X$};
    \node[AroDarkGreen] at (.75, 1) {$Z$};
    \node[AroDarkGreen] at (-.25, 2) {$Z$};
    \node[cyan] at (2.7, 2.5) {$\widehat \gamma$};
    \node[violet!70!white] at (2.3, 3.5) {$\gamma$};
    \draw[dashed, thick, AroGray] (-1.1, .5) -- (-.1, .5) -- (3.5, 4.1);
    \node[AroGray] at (-.5, 3.5) {$\Lambda$};
    \end{tikzpicture}
    \caption{The geometric setup to show violation of uniqueness of purifications for the cluster state. 
    The gray dashed line denotes the boundary of $\Lambda$.
    The indicated Pauli matrices show the action of the operator $K_\gamma$ for the half-infinite path $\gamma$ (purple vertices, enlarged for clarity). 
    The vertex $v_0$ (blue, unfilled) is the only vertex in $\Lambda^c \cap \Gamma$ on which $K_\gamma$ acts nontrivially.
    The blue/cyan vertices (including $v_0$) comprise the bi-infinite path $\widehat{\gamma}$.
    }
    \label{fig:UoPViolation}
\end{figure}

We first show that the states given by $\Omega$ and $Z_{v_0} \Omega$ agree on all observables in $\cR_c(\Lambda^c)$. 
It suffices to show that they agree for all $a\in \fA(\Lambda^c)_{\loc}$ since this is $\sigma$-weakly dense in $\cR_c(\Lambda^c)$ and vector states are normal. 
Let  $a\in \fA(\Lambda^c)_{\loc}$. 
Then there exists a finite diagonal subpath $\tilde\gamma \subset \gamma$ with the same starting vertex as $\gamma$ such that $Z_{v_0}K_{\tilde \gamma} = K_{\tilde \gamma} Z_{v_0}$ acts as the identity on $\supp(a)$.
We then have that 
\begin{equation}
\langle Z_{v_0} \Omega, a Z_{v_0} \Omega \rangle
=
\langle Z_{v_0} K_{\tilde\gamma} \Omega, a Z_{v_0} K_{\tilde\gamma} \Omega \rangle
=
\langle \Omega, Z_{v_0} K_{\tilde\gamma} a Z_{v_0} K_{\tilde\gamma} \Omega \rangle
=
\langle \Omega, a \Omega \rangle.
\end{equation}

We now show that for any unitary $u \in \cR_c(\Lambda)$, we have that $\langle \Omega, uZ_{v_0} \Omega \rangle = 0$. 
Note that it suffices to prove the statement for $u \in \fA(\Lambda)_{\loc}$. 
Let $u \in \fA(\Lambda)_{\loc}$, and let $\widehat \gamma$ be a bi-infinite diagonal path in $\Lambda^c$ running parallel to the bounding ray of slope $\pm 1$. 
We assume that $\widehat\gamma$ lies right along the boundary, so that $v_0 \in \widehat\gamma$ (see \cref{fig:UoPViolation}). 
Note that such a path exists since we took $\arg(\Lambda) \leq \pi$. 
Since $u \in \fA(\Lambda)_{\loc}$ and $\widehat\gamma \subset \Lambda^c \cap \Gamma$, for any increasing sequence $\widehat\gamma_n$ of finite diagonal paths such that $\bigcup \widehat\gamma_n = \widehat\gamma$, there exists $N \in \bbN$ such that for all $n \geq N$, we have $\supp(u) \cap \supp(K_{\widehat\gamma_n}) = \emptyset$.
Hence $[K_{\widehat\gamma}, u] = 0$. 
Additionally, we have that $K_{\widehat\gamma}\Omega = \Omega$.
However, $K_{\widehat\gamma} Z_{v_0} = - Z_{v_0} K_{\widehat\gamma}$ since $v_0 \in \widehat\gamma$. 
We thus have that 
\begin{equation}
\langle \Omega, uZ_{v_0} \Omega \rangle
=
\langle \Omega, uZ_{v_0} K_{\widehat\gamma} \Omega \rangle
=
- \langle \Omega, K_{\widehat\gamma} uZ_{v_0} \Omega \rangle
=
- \langle K_{\widehat\gamma} \Omega, uZ_{v_0} \Omega \rangle
=
-\langle \Omega, uZ_{v_0} \Omega \rangle
\end{equation}
so $\langle \Omega, uZ_{v_0} \Omega \rangle = 0$ as desired.
\end{proof}

\begin{rem}
One can show that the local topological order (LTO) axioms of \cite{MR4945955} are satisfied for the cluster state by adapting the argument given in that paper for the toric code.
Hence these axioms do not imply strict Haag duality. 
In \cite{2605.10693}, an additional axiom was formulated that implies strict Haag duality.
\end{rem}

While the cluster state is topologically trivial, it exhibits nontrivial subsystem symmetry-protected topological (SSPT) order \cite{PhysRevB.98.035112, PhysRevB.98.235121, PhysRevLett.122.090501}.
We now show that this violation of Haag duality is an invariant for the subsystem symmetry-protected topological (SSPT) phase. 
We use the definition of the SSPT phase from \cite{PhysRevLett.122.090501}.\footnote{We thank Paul Herringer for helping us understand SSPT phases. 
Our entire discussion of SSPT phases (including \cref{prop:SSPTInvarianceOfUoPViolation}) is based upon insights that he provided to us. Of course all potential errors are due to us.}
This definition provides a stricter equivalence than the definition in \cite{PhysRevB.98.235121}, but it is closer to the definition for SPT phases. 
(The definition in \cite{PhysRevB.98.235121} does not have a natural formalization in our operator-algebraic language.)
For a bi-infinite diagonal path $\gamma \subset \Gamma$, we let $\beta_\gamma \colon \fA \to \fA$ be the automorphism obtained by conjugating by Pauli $X$ operators acting at the vertices in $\gamma$. 

\begin{defn}[{\cite{PhysRevLett.122.090501}}]
Suppose $\omega_1, \omega_2 \colon \fA \to \bbC$ are short-range entangled states satisfying that $\omega_i \circ \beta_\gamma = \omega_i$ for all bi-infinite diagonal paths $\gamma$. 
We say that $\omega_1, \omega_2$ are in the \emph{same SSPT phase} if there is a finite-depth quantum circuit $\alpha \colon \fA \to \fA$ such that $\omega_2 = \omega_1 \circ \alpha$ and each of the unitaries comprising $\alpha$ is fixed by $\beta_\gamma$ for all bi-infinite diagonal paths $\gamma$. 
\end{defn}
We note that the condition on $\alpha$ is a much stronger condition than $\alpha \circ \beta_\gamma = \beta_\gamma \circ \alpha$.
In particular, observe that each layer $\alpha_k$ of the circuit $\alpha = \alpha_n \circ \alpha_{n-1} \circ\cdots \circ \alpha_1$ must already commute with $\beta_\gamma$.

We observe that $\omega_c$ is a short-range entangled state for which $\omega_c \circ \beta_\gamma = \omega_c$ for all bi-infinite diagonal paths $\gamma$.
Indeed, this follows since $\alpha_c$ is a finite-depth quantum circuit (hence $\omega_c$ is short-range entangled) and in the representation of the cluster state $\beta_\gamma = \Ad(K_\gamma)$ for each bi-infinite diagonal path $\gamma$ (cp. Lemma~\ref{lem:string-operators}). 

\begin{rem}
One way to obtain a state with subsystem symmetry is to stack infinitely many 1D SPT states. 
(These are termed ``weak" SSPTs in \cite{PhysRevB.98.235121}.)
The authors in \cite{PhysRevB.98.235121} write down a definition for SSPT phases in which these weak SSPTs are trivial. 
However, in the definition from \cite{PhysRevLett.122.090501} that we use, these weak SSPTs are not necessarily trivial. 
\end{rem}

\begin{prop}
\label[proposition]{prop:SSPTInvarianceOfUoPViolation}
Suppose $\omega \colon \fA \to \bbC$ is in the same SSPT phase as $\omega_c$, i.e., $\omega = \omega_c \circ \alpha$ and $\alpha$ is a finite-depth quantum circuit composed of unitaries that are fixed by $\beta_\gamma$ for all bi-infinite diagonal paths $\gamma$. 
Let $\pi_\omega \colon \fA \to B(\cH_\omega)$ denote the GNS representation for $\omega$. 
If $\Lambda$ is a cone with a bounding ray with slope $\pm 1$, then $\pi_\omega(\fA(\Lambda))'' \subsetneq \pi_\omega(\fA(\Lambda^c))'$. That is, strict Haag duality fails for the cone $\Lambda$.
\end{prop}

\begin{proof}
First, since $\omega = \omega_c \circ \alpha$, we have that $\pi_c \circ \alpha$ is a GNS representation of $\omega$. 
Hence it suffices to show that $\pi_c(\alpha(\fA(\Lambda)))'' \subsetneq \pi_c(\alpha(\fA(\Lambda^c)))'$.
We adapt the argument for the cluster state given in \cref{prop:DiagonalCutViolationOfUoP}.
As before, we assume that $\arg(\Lambda) \leq \pi$, and the other case can be proved by interchanging $\Lambda$ and $\Lambda^c$. 
We again use the result in \cite{MR5026085} that Haag duality is equivalent to uniqueness of purifications.

We consider the geometric setup of \cref{prop:DiagonalCutViolationOfUoP}, as depicted in \cref{fig:UoPViolation}.
Specifically, we take a half-infinite diagonal path $\gamma \subset \Lambda \cap \Gamma$ along the bounding ray with slope $\pm 1$ such that there is only one vertex $v_0 \in \Lambda^c \cap \Gamma$ on which $K_\gamma$ acts nontrivially. 
We let $\xi$ denote the extension of $\gamma$ into a bi-infinite path. 

We now define a set $S_0$ corresponding to the ``past lightcone" of the starting point of $K_\gamma$ relative to the circuit $\alpha$ as follows.
We let $\supp(K_\gamma)$ denote the vertices that are eventually in $\supp(K_{\gamma_n})$ for any increasing sequence of finite paths $\gamma_n$ satisfying $\bigcup \gamma_n = \gamma$.
If there is no unitary $u$ in the circuit $\alpha$ for which $\supp(u) \cap \supp(K_\gamma) \neq \emptyset$ and $\supp(u) \cap \supp(K_\gamma) \neq \supp(u) \cap \xi$, we define $S_0 \coloneqq \supp(K_\gamma) \setminus \gamma$.
Otherwise, we inductively define subsets $\cU_k$ of unitaries in different layers of the circuit $\alpha^{-1}$. 
Let $j_1$ denote the first layer of the circuit that contains a unitary $u$ satisfying that $\supp(u) \cap \supp(K_\gamma) \neq \emptyset$ and $\supp(u) \cap \supp(K_\gamma) \neq \supp(u) \cap \xi$.
We define $\cU_1$ to be the set of all unitaries $u$ in the $j_1$th layer for which $\supp(u) \cap \supp(K_\gamma) \neq \emptyset$ and $\supp(u) \cap \supp(K_\gamma) \neq \supp(u) \cap \xi$. 
For $k > 1$, we let $j_k > j_{k - 1}$ denote the first layer that contains a unitary whose support intersects that of a unitary in $\cU_{k - 1}$, and we define $\cU_k$ to be the set of all such unitaries in the $j_k$th layer.
We define $S_0 \coloneqq \bigcup_k \bigcup_{u \in \cU_k} \supp(u)$, and we define $K_{\gamma|S_0} \in \fA(S_0)$ to be the operator that acts as $K_\gamma$ on those vertices in $S_0$. Such an operator exists, because $K_{\gamma}$ acts as a tensor product of onsite unitaries on each finite region.

We claim that the states given by $\Omega$ and $K_{\gamma|S_0}\Omega$ demonstrate a violation of uniqueness of purifications. 
As before, we identify $\pi_c(\fA)$ with $\fA$ for ease of notation. 

We first show that for every $x \in \pi_c(\alpha(\fA(\Lambda^c)))''$, we have that $\langle \Omega, x \Omega\rangle = \langle K_{\gamma|S_0}\Omega, x K_{\gamma|S_0} \Omega \rangle$. 
Note that it suffices to show this claim for $x \in \pi_c(\alpha(\fA(\Lambda^c))_{\loc})$. 
For a sufficiently long finite subpath $\tilde \gamma \subset \gamma$ with the same starting point as $\gamma$, we can repeat the procedure used to define $S_0$ to define a set $S_1 \subset \Gamma$ about the other endpoint of $\tilde \gamma$. 
Since $\alpha$ has finite-depth, there exists $r > 0$ independent of $\tilde \gamma$ such that $S_1$ is contained in a ball of radius $r$ about this other endpoint of $\tilde \gamma$. 
We define $K_{\tilde \gamma|S_1}$ analogously to $K_{\gamma |S_0}$. 
Since $\alpha^{-1}$ is a finite-depth quantum circuit whose component unitaries are fixed by $\beta_\xi$, we have that $\alpha^{-1}(K_{\tilde \gamma}) = \alpha^{-1}(K_{\gamma|S_0}) \left(\bigotimes_{v \in \tilde \gamma \setminus S} X_v \right) \alpha^{-1}(K_{\tilde \gamma|S_1})$, where $S = S_0 \cup S_1$.\footnote{Note that $\tilde \gamma$ must be sufficiently long for this formula for $\alpha^{-1}(K_{\tilde \gamma})$ to hold.} 
Now, let $x \in \pi_c(\alpha(\fA(\Lambda^c))_{\loc})$. 
Then $x = \pi_c(\alpha(y))$ for some $y \in \fA(\Lambda^c)_{\loc}$. 
We choose a sufficiently long finite subpath $\tilde \gamma \subset \gamma$ with the same starting point as $\gamma$ such that $\supp(y) \cap \supp(\alpha^{-1}(K_{\tilde \gamma|S_1})) = \emptyset$. 
Then since $\tilde \gamma \subset \gamma \subset \Lambda$, we have that $[y, \alpha^{-1}(K_{\gamma|S_0} K_{\tilde \gamma})] = 0$.
Thus we have that 
\begin{align}
\langle K_{\gamma|S_0} \Omega, x K_{\gamma|S_0} \Omega \rangle
&=
\langle K_{\gamma|S_0} K_{\tilde \gamma} \Omega, \alpha(y) K_{\gamma|S_0} K_{\tilde \gamma} \Omega \rangle
\\&=
\langle \Omega, K_{\gamma|S_0} K_{\tilde \gamma} \alpha(y) K_{\gamma|S_0} K_{\tilde \gamma} \Omega \rangle
\\&=
\langle \Omega, \alpha(\alpha^{-1}(K_{\gamma|S_0} K_{\tilde \gamma}) y \alpha^{-1}(K_{\gamma|S_0} K_{\tilde \gamma})) \Omega \rangle
\\&=
\langle \Omega, \alpha(y) \Omega\rangle
\\&=
\langle \Omega, x \Omega \rangle.
\end{align}

It remains to show that for any unitary $u \in \pi_c(\alpha(\fA(\Lambda)))''$ we have $\langle \Omega, uK_{\gamma|S_0}\Omega \rangle = 0$. 
It suffices to prove the statement for $u \in \pi_c(\alpha(\fA(\Lambda)))$. 
Let $u \in \pi_c(\alpha(\fA(\Lambda)))$. 
Then there exists a unitary $w \in \fA(\Lambda)$ such that $u = \pi_c(\alpha(w))$. 
As in the proof of \cref{prop:DiagonalCutViolationOfUoP}, we take $\widehat{\gamma} \subset \Lambda^c \cap \Gamma$ to be a bi-infinite diagonal path along the bounding ray of slope $\pm 1$ satisfying that $v_0 \in \widehat{\gamma}$. 
Since $v_0$ is the only vertex in $\Lambda^c \cap \Gamma$ on which $K_{\gamma|S_0}$ acts nontrivially, we have that $K_{\widehat{\gamma}} K_{\gamma|S_0} = - K_{\gamma|S_0} K_{\widehat{\gamma}}$.
Now, $K_{\widehat{\gamma}}$ implements the automorphism $\beta_{\widehat{\gamma}} \colon \fA \to \fA$, and $\beta_{\widehat{\gamma}}(w) = w$ since $w \in \fA(\Lambda)$. 
Furthermore, $\beta_{\widehat{\gamma}} \circ \alpha = \alpha \circ \beta_{\widehat{\gamma}}$ since $\alpha$ is built out of unitaries that are fixed by $\beta_{\widehat \gamma}$.
We thus have that 
\begin{align}
\langle \Omega, uK_{\gamma|S_0} \Omega \rangle
&=
\langle K_{\widehat{\gamma}} \Omega, \alpha(w) K_{\gamma|S_0} K_{\widehat{\gamma}} \Omega \rangle
=
-\langle \Omega, K_{\widehat{\gamma}} \alpha(w) K_{\widehat{\gamma}} K_{\gamma|S_0} \Omega \rangle
\\&=
-\langle \Omega, \beta_{\widehat{\gamma}}(\alpha(w)) K_{\gamma|S_0} \Omega \rangle
=
-\langle \Omega, \alpha(\beta_{\widehat{\gamma}}(w)) K_{\gamma|S_0} \Omega \rangle
\\&=
-\langle \Omega, \alpha(w) K_{\gamma|S_0} \Omega \rangle
=
-\langle \Omega, uK_{\gamma|S_0} \Omega \rangle.
\end{align}
Hence $\langle \Omega, uK_{\gamma|S_0} \Omega \rangle = 0$ as desired.
\end{proof}

\begin{rem}
The violation of Haag duality along these diagonal cuts is related to the spurious topological entanglement entropy (TEE) of the cluster state \cite{PhysRevLett.122.140506}.
Crucially, this spurious TEE depends on the shape of the region. 
It is not a topological property.
Because of this, the TEE can be used to show that the entropic characterization of Haag duality given in \cite{2609.13550} is violated, although the computation is a bit involved. 
The spurious TEE was shown in \cite{PhysRevLett.122.140506} to be an invariant of the SSPT phase.
In fact, the authors in \cite{PhysRevLett.122.140506} show that the spurious TEE is present in every nontrivial SSPT phase as defined in \cite{PhysRevB.98.235121}.
We would therefore expect the same to hold true for violations of strict Haag duality provided a rigorous formulation of the SSPT phases defined in \cite{PhysRevB.98.235121}. 
\end{rem}

\subsection{A toric code-based example}\label{sec:toric-code-example}

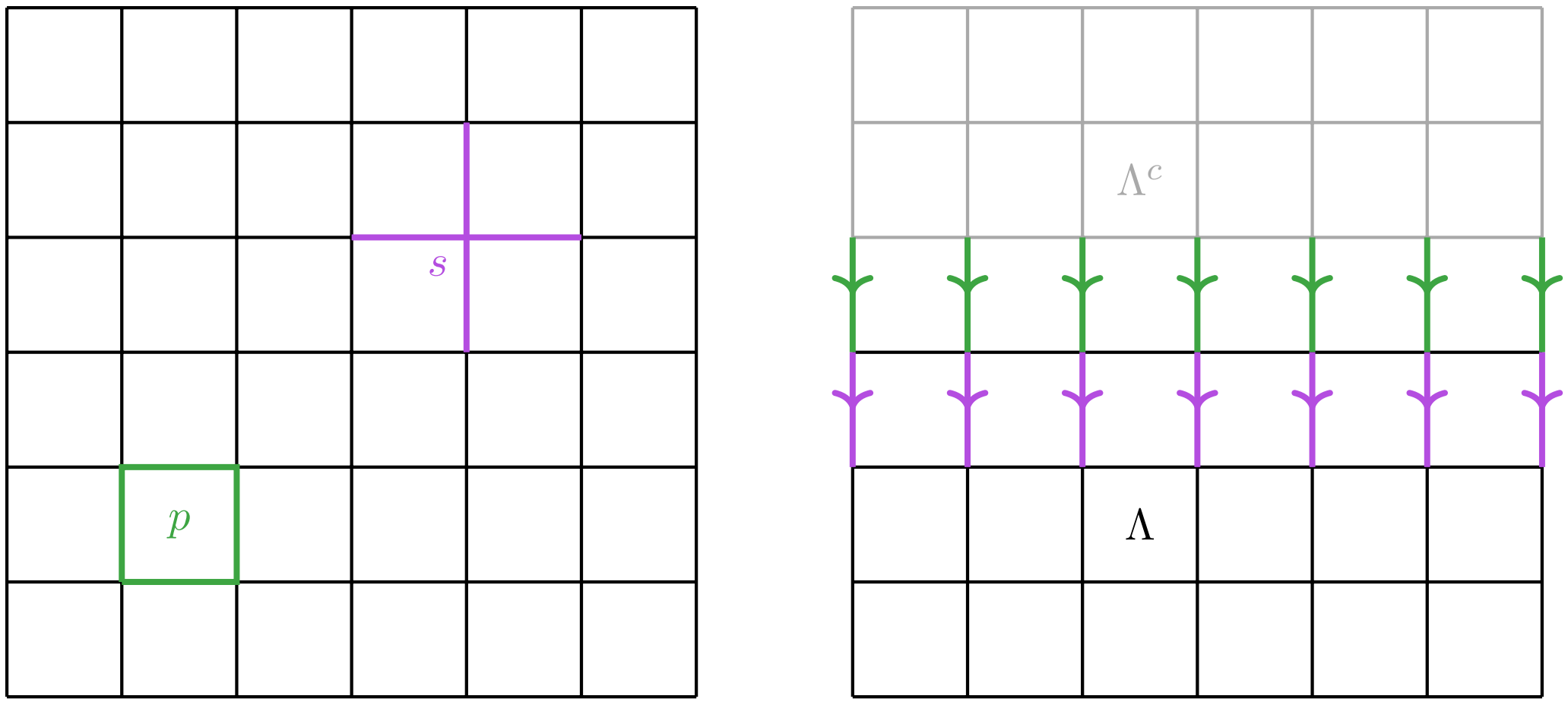
\begin{figure}[!ht]
\begin{subfigure}[t]{0.4\linewidth}
\centering
\begin{tikzpicture}
\draw[thick] (0,0) grid (6,6);
\draw[AroDarkGreen, line width=1.5pt] (1, 1) -- (1, 2) -- (2, 2) -- (2, 1) -- (1, 1);
\node[AroDarkGreen] at (1.5, 1.5) {$p$};
\draw[violet!70!white, line width=1.5pt] (4, 3) -- (4, 5);
\draw[violet!70!white, line width=1.5pt] (3, 4) -- (5, 4);
\node[violet!70!white] at (3.75, 3.75) {$s$};
\end{tikzpicture}
\caption{A star and plaquette on the square lattice}
\label{fig:StarPlaquette}
\end{subfigure}
\hspace{5mm}
\begin{subfigure}[t]{0.4\linewidth}
\centering
\begin{tikzpicture}
\draw[thick] (0, 0) grid (6, 3);
\draw[thick, AroGray] (0, 4) grid (6, 6);
\foreach \n in {0, ..., 6}
{
\draw[AroDarkGreen, line width=1.5pt, mid>] (\n, 4) -- (\n, 3);
\draw[violet!70!white, line width=1.5pt, mid>] (\n, 3) -- (\n, 2);
}
\node at (2.5, 1.5) {$\Lambda$};
\node[AroGray] at (2.5, 4.5) {$\Lambda^c$};
\end{tikzpicture}
\caption{Modifying the toric code by applying CNOT gates along the colored edges. 
The lattice is bipartitioned into black/purple edges and gray/green edges.}
\label{fig:ModifiedTC}
\end{subfigure}
\caption{Illustrating the toric code model and how we modify it.}
\label{fig:ToricCode}
\end{figure}

We now consider an example that is based on the toric code \cite{MR1951039}.
We associate $\bbC^2$ to each edge in a 2-dimensional square lattice $\Gamma$, and we let $\fA$ denote the resulting quasi-local algebra. 
The toric code Hamiltonian is built out of two types of terms, namely star terms and plaquette terms. 
We say that a \emph{star} $s$ is the collection of edges in $\Gamma$ that are adjacent to some vertex, and a \emph{plaquette} $p$ is the collection of edges that border some face (\cref{fig:StarPlaquette}). 
We then define the following operators for each star $s$ and a plaquette $p$:
\begin{equation}
A_s
\coloneqq
\bigotimes_{e \in s} X_e,
\qquad\qquad
B_p
\coloneqq
\bigotimes_{e \in p} Z_e.
\end{equation}
The toric code Hamiltonian $H^{TC}$ is then given on finite regions $\Lambda$ by 
\begin{equation}
H^{TC}_\Lambda
\coloneqq
\sum_{s \subset \Lambda} \frac{\mathds{1} - A_s}{2} + \sum_{p \subset \Lambda} \frac{\mathds{1} - B_p}{2}
\end{equation}
There is a unique frustration-free ground state $\omega_{TC}$ for this Hamiltonian; in other words, $\omega_{TC}$ is the unique state satisfying that $\omega_{TC}(A_s) = \omega_{TC}(B_p) = 1$ for all stars $s$ and plaquettes $p$ \cite{MR2345476}. 

We modify the toric code as follows. 
We consider a line of horizontal edges, and we consider pairs of adjacent edges, with one edge on each side of the horizontal line (\cref{fig:ModifiedTC}). 
For each pair $k$ of such edges, we apply a CNOT gate $\mathsf{CNOT}_k$, where the bottom edge is controlled by the top edge. 
We then consider the automorphism $\alpha_{CX} \colon \fA \to \fA$ given by
\begin{equation}
\label{eq:CNOTAutomorphism}
\alpha_{CX}(a)
\coloneqq
\left(\bigotimes \mathsf{CNOT}_k \right) a \left(\bigotimes \mathsf{CNOT}_k^* \right),
\qquad\qquad
a \in \fA_{\loc}.
\end{equation}
We then define the state $\omega_{CT} \coloneqq \omega_{TC} \circ \alpha_{CX}$. 
Note that $\omega_{CT}$ is not translation invariant in the vertical direction; however, by applying an automorphism of the form in \cref{eq:CNOTAutomorphism} along every other horizontal line, one can construct a state that is invariant under vertical translations by two lattice cells. 
For simplicity, we work with $\omega_{CT}$, but our proofs also apply to the state obtained by applying additional automorphisms of the form in \cref{eq:CNOTAutomorphism}. 

We now discuss how star and plaquette terms transform under $\alpha_{CX} = \alpha_{CX}^{-1}$. 
First, consider a vertex along the horizontal line of CNOT gates, so that the star $s$ at that vertex contains a pair of edges on which a CNOT gate acts. 
(In \cref{fig:ModifiedTC}, such a star $s$ would contain a green edge and a purple edge.)
We then have that 
\begin{equation}
\alpha_{CX}(A_s)
=
\alpha_{CX} \left( 
\tikzmath{
\draw[thick] (-.75, 0) -- (.75, 0);
\draw[AroDarkGreen, thick] (0, 0) -- (0, .75); 
\draw[violet!70!white, thick] (0, 0) -- (0, -.75); 
\node at (-.5, .2) {$\scriptstyle X$};
\node at (.5, .2) {$\scriptstyle X$};
\node[AroDarkGreen] at (-.2, .5) {$\scriptstyle X$};
\node[violet!70!white] at (-.2, -.5) {$\scriptstyle X$};
}
\right)
=
\tikzmath{
\draw[thick] (-.75, 0) -- (.75, 0);
\draw[AroDarkGreen, thick] (0, 0) -- (0, .75); 
\draw[violet!70!white, thick] (0, 0) -- (0, -.75); 
\node at (-.5, .2) {$\scriptstyle X$};
\node at (.5, .2) {$\scriptstyle X$};
\node[AroDarkGreen] at (-.2, .5) {$\scriptstyle X$};
\node[violet!70!white] at (-.2, -.5) {$ \mathds{1}$};
}\,.
\end{equation}
Now, consider a plaquette $p$ just below the horizontal line across which the CNOT gates act; in \cref{fig:ModifiedTC}, such a plaquette would contain two purple edges. 
We then have that 
\begin{equation}
\alpha_{CX}(B_p)
=
\alpha_{CX} \left( 
\tikzmath{
\draw[thick] (0, 0) -- (.75, 0);
\draw[thick] (0, -.75) -- (.75, -.75);
\draw[violet!70!white, thick] (0, -.75) -- (0, 0);
\draw[violet!70!white, thick] (.75, -.75) -- (.75, 0);
\draw[AroDarkGreen, thick] (0, 0) -- (0, .75);
\draw[AroDarkGreen, thick] (.75, 0) -- (.75, .75);
\node at (.375, .2) {$\scriptstyle Z$};
\node at (.375, -.55) {$\scriptstyle Z$};
\node[violet!70!white] at (-.2, -.375) {$\scriptstyle Z$};
\node[violet!70!white] at (.95, -.375) {$\scriptstyle Z$};
\node[AroDarkGreen] at (-.2, .375) {$\mathds{1}$};
\node[AroDarkGreen] at (.95, .375) {$\mathds{1}$};
}
\right)
=
\tikzmath{
\draw[thick] (0, 0) -- (.75, 0);
\draw[thick] (0, -.75) -- (.75, -.75);
\draw[violet!70!white, thick] (0, -.75) -- (0, 0);
\draw[violet!70!white, thick] (.75, -.75) -- (.75, 0);
\draw[AroDarkGreen, thick] (0, 0) -- (0, .75);
\draw[AroDarkGreen, thick] (.75, 0) -- (.75, .75);
\node at (.375, .2) {$\scriptstyle Z$};
\node at (.375, -.55) {$\scriptstyle Z$};
\node[violet!70!white] at (-.2, -.375) {$\scriptstyle Z$};
\node[violet!70!white] at (.95, -.375) {$\scriptstyle Z$};
\node[AroDarkGreen] at (-.2, .375) {$\scriptstyle Z$};
\node[AroDarkGreen] at (.95, .375) {$\scriptstyle Z$};
}.
\end{equation}

We let $(\pi_{CT}, \cH, \Omega)$ denote the GNS representation for $\omega_{CT}$, and we let $\cR_{CT}(\Delta) \coloneqq \pi_{CT}(\fA(\Delta))''$ for any $\Delta \subset \Gamma$. 

\begin{prop}
\label[proposition]{prop:ModifiedTC-FailureOfHD}
Let $\Lambda \subset \bbR^2$ be a cone such that $\Lambda \cap \Gamma$ and $\Lambda^c \cap \Gamma$ are the regions depicted in \cref{fig:ModifiedTC}.
Then $\cR_{CT}(\Lambda) \subsetneq \cR_{CT}(\Lambda^c)'$.
That is, Haag duality fails for the cone $\Lambda$.
\end{prop}

\begin{proof}
The proof of this result is analogous to the proof of \cref{prop:DiagonalCutViolationOfUoP}. 
By \cite{MR5026085}, it suffices to construct states $\Phi, \Psi \in \cH$ such that $\langle \Phi, x \Phi\rangle = \langle \Psi, x\Psi \rangle$ for all $x \in \cR_{CT}(\Lambda^c)$ but there exists $\varepsilon > 0$ such that for every unitary $u \in \cR_{CT}(\Lambda)$, we have $|\langle \Psi, u\Phi \rangle| < 1 - \varepsilon$. 
We take $e_0$ to be one of the green edges in \cref{fig:ModifiedTC}. 
We claim taking $\Psi = \Omega$ and $\Phi = Z_{e_0} \Omega$ suffices. 
(For ease of notation, we identify $\pi_{CT}(\fA)$ with $\fA$ throughout this proof.)

To see that $\langle Z_{e_0}\Omega, x Z_{e_0}\Omega\rangle = \langle \Omega, x\Omega \rangle$ for all $x \in \cR_{CT}(\Lambda^c)$, it suffices to show the equality for all $x \in \fA(\Lambda^c)_{\loc}$. 
Let $x \in \fA(\Lambda^c)_{\loc}$, and let $e$ be a green edge in \cref{fig:ModifiedTC} that lies outside $\supp(x)$. 
Let $\hat e_0$ and $\hat e$ be the purple edges directly below $e_0$ and $e$ respectively, and let $p_1, \dots, p_n$ be the sequence of plaquettes between $\hat e_0$ and $\hat e$.
Then $K \coloneqq \prod_n \alpha_{CX} (B_{p_n})$ fixes $\Omega$, and $K$ acts as $Z$ on $e_0$ and $e$ but acts as $\mathds{1}$ on every other edge in $\Lambda^c$. 
Hence $[Z_{e_0} K, x] = 0$, so we have that 
\begin{equation}
\langle Z_{e_0}\Omega, x Z_{e_0}\Omega\rangle
=
\langle Z_{e_0}K\Omega, x Z_{e_0}K\Omega\rangle
=
\langle \Omega, Z_{e_0} K x Z_{e_0} K\Omega\rangle
=
\langle \Omega, x \Omega \rangle.
\end{equation}

Finally, we show that $\langle \Omega, uZ_{e_0} \Omega \rangle = 0$ for all $u \in \cR_{CT}(\Lambda)$. 
Note that it suffices to show the equality for all $u \in \fA(\Lambda)_{\loc}$. 
We consider the collection $S$ of all stars along the line of CNOT gates, i.e., the collection of all stars containing both a green and a purple edge in \cref{fig:ModifiedTC}. 
Then $\prod_{s \in S} \alpha_{CX}(A_s)$ converges in SOT to a unitary $v \in B(\cH)$ that acts as $X$ on the green edges in \cref{fig:ModifiedTC} and as $\mathds{1}$ on all other edges. 
We thus have that $[v, u] = 0$ for all $u \in \fA(\Lambda)_{\loc}$, but $vZ_{e_0} = -Z_{e_0}v$. 
Hence we have that 
\begin{equation}
\langle \Omega, uZ_{e_0} \Omega \rangle
=
\langle \Omega, uZ_{e_0} v\Omega \rangle
=
-\langle \Omega, vuZ_{e_0} \Omega \rangle
=
-\langle v\Omega, uZ_{e_0} \Omega \rangle
=
-\langle \Omega, uZ_{e_0} \Omega \rangle,
\end{equation}
so $\langle \Omega, uZ_{e_0} \Omega \rangle = 0$.
\end{proof}

\begin{rem}
By analogy with the proof of \cref{prop:DiagonalCutViolationOfUoP}, we see that Haag duality fails for any cone $\Lambda$ that has a bounding ray just above the horizontal line along which the CNOT gates are applied. 
If one pairs up all neighboring vertical edges and applies CNOT gates to each pair, then Haag duality would fail for any cone $\Lambda$ with a bounding ray just above a horizontal line bisecting such a pair.
\end{rem}

\begin{rem}
One can also construct a region for the usual toric code that resembles a cone but violates Haag duality. 
Specifically, one can add to the half-plane depicted in \cref{fig:ModifiedTC} a disjoint horizontal line of edges parallel to the boundary of the half-plane. 
The region $\Lambda$ obtained in this way is a disjoint union of two simply connected regions and is therefore a degenerate case of the example discussed in \cite{MR3135456, 1608.02618, MR5026085}. 
Indeed, one can localize an $e$ excitation inside the horizontal line, so the argument in \cite{MR5026085} based on uniqueness of purifications still holds in this case. 
\end{rem}

\section{Inclusions of cone von Neumann algebras for cluster state}
\label{sec:cluster-state}
We adopt the notation from \cref{sec:ClusterState}. 
Specifically, $\pi_c \colon \fA \to B(\cH)$ will denote the GNS representation for the infinite-volume cluster state, and $\cR_c(\Lambda) \coloneqq \pi_c(\fA(\Lambda))''$. 
In \cref{prop:DiagonalCutViolationOfUoP}, we showed that if $\Lambda$ is a cone with a bounding ray having slope $\pm 1$, then $\cR_c(\Lambda) \subsetneq \cR_c(\Lambda^c)'$. 
Since the infinite-volume cluster state $\omega_c$ is a pure state on a quantum spin system, we have that $\cR_c(\Lambda) \subset \cR_c(\Lambda^c)'$ is an irreducible subfactor. 
In this section, we compute this subfactor inclusion and clarify the relation to steering.

\begin{figure}[!ht]
\begin{subfigure}[t]{0.4\linewidth}
\resizebox{\linewidth}{!}{
\begin{tikzpicture}
\foreach \n in {0, ..., 2}
{
\foreach \m in {0, ..., 5}
{
\filldraw (\n, \m) circle (0.05cm);
}
}
\foreach \n in {3, ..., 6}
{
\foreach \m in {0, 1}
{
\filldraw (\n, \m) circle (0.05cm);
}
}
\draw[thick, cyan] (3, 2) circle (0.05cm);
\foreach \n in {4, ..., 6}
{
\filldraw (\n, 2) circle(0.05cm);
}
\foreach \n in {3, ..., 6}
{
\foreach \m in {3, ..., 5}
{
\ifnum \n = \m
\filldraw[violet!70!white] (\n, \n) circle (0.075cm);
\node[AroDarkGreen] at (\n - .25, \n) {$X$};
\else
\filldraw (\n, \m) circle (0.05cm);
\fi
}
}
\node[AroDarkGreen] at (1.75, 3) {$Z$};
\node[AroDarkGreen] at (2.75, 2) {$Z$};
\node[cyan] at (3.25, 2.2) {$v_R$};
\node[violet!70!white] at (4.25, 4.5) {$\gamma_R$};
\draw[thick, dashed, AroGray] (0, 1.5) -- (1.9, 1.5) -- (5.5, 5.1);
\node[AroGray] at (.5, 4.5) {$\Lambda$};
\end{tikzpicture}
}
\caption{The case where $\arg(\Lambda) \leq \pi$. 
The vertex $v_R$ is the cyan unfilled vertex.}
\label{fig:SmallAngleConeBoundaryRayGenerators}
\end{subfigure}
\hspace{5mm}
\begin{subfigure}[t]{0.4\linewidth}
\resizebox{\linewidth}{!}{
\begin{tikzpicture}
\foreach \n in {0, 1}
{
\foreach \m in {0, ..., 5}
{
\filldraw (\n, \m) circle (0.05cm);
}
}
\foreach \n in {2, ..., 6}
{
\foreach \m in {0, ..., 5}
{
\ifnum \n = \numexpr \m + 1 \relax
\filldraw[violet!70!white] (\n, \m) circle (0.075cm);
\node[AroDarkGreen] at (\n - .25, \m) {$X$};
\else
\filldraw (\n, \m) circle (0.05cm);
\fi
}
}
\node[AroDarkGreen] at (.75, 1) {$Z$};
\node[AroDarkGreen] at (1.75, 0) {$Z$};
\node[violet!70!white] at (5.75, 4.5) {$\gamma_R$};
\draw[thick, dashed, AroGray] (0, 1.5) -- (1.9, 1.5) -- (5.5, 5.1);
\node[AroGray] at (5.5, .5) {$\Lambda$};
\end{tikzpicture}
}
\caption{The case where $\arg(\Lambda) > \pi$. 
In this case $V_R = \emptyset$.}
\label{fig:LargeAngleConeBoundaryRayGenerators}
\end{subfigure}
\caption{Half-infinite diagonal paths $\gamma_R \subset \Lambda$ for cones $\Lambda$ with a diagonal bounding ray $R$.
The gray dashed lines denote the boundary of $\Lambda$.
The action of $K_{\gamma_R}$ is indicated by the Pauli operators. 
Note that the cone $\Lambda$ corresponds to the top left part in (a) and the bottom right part in (b).}
\label{fig:ConeBoundaryRayGenerators}
\end{figure}

For each bounding ray $R$ of $\Lambda$ with slope $\pm 1$, we consider a half-infinite diagonal path $\gamma_R \subset \Lambda \cap \Gamma$ along the bounding ray $R$ that satisfies the following conditions (see \cref{fig:ConeBoundaryRayGenerators}). 
We choose a sequence of finite diagonal paths $(\gamma_{R, n})$ such that $\bigcup \gamma_{R, n} = \gamma_R$. 
We require that $\supp(K_{\gamma_{R, n}})$ intersects with $\Lambda^c \cap \Gamma$ for all $n$. 
However, we also require that there is a subset $V_R \subset \Lambda^c \cap \Gamma$ consisting of at most one vertex $v_R$ such that for any finite region $S \subset \Lambda^c \cap \Gamma$, we have for large enough $n$ that $K_{\gamma_{R, n}}$ acts as $Z$ on those vertices in $V_R$ and identity on all other vertices in $S$. 
Note that $v_R$, if it exists, is adjacent to the terminal vertex of $\gamma_R$. 
If $\arg(\Lambda) \leq \pi$, then we must have that $V_R \neq \emptyset$ (see \cref{fig:SmallAngleConeBoundaryRayGenerators}).
However, if $\arg(\Lambda) > \pi$, then $V_R = \emptyset$ is possible, and we take $\gamma_R$ so that this holds (see \cref{fig:LargeAngleConeBoundaryRayGenerators}). 
The main result is the following. 

\begin{thm}
\label[theorem]{thm:InclusionsForClusterState}
Let $\Lambda$ be a cone that has a boundary ray with slope $\pm 1$.
If $\arg(\Lambda) \leq \pi$, then we have that $\cR_c(\Lambda^c)' = \cR_c(\Lambda) \vee \left(\bigvee_R \{Z_{v_R} K_{\gamma_R}\}\right)$, where $R$ ranges over all bounding rays with slope $\pm 1$. 
If $\arg(\Lambda) > \pi$, then $\cR_c(\Lambda^c)' = \cR_c(\Lambda) \vee \left(\bigvee_R \{K_{\gamma_R}\}\right)$, where $R$ again ranges over all bounding rays with slope $\pm 1$ and we take $\gamma_R$ so that $V_R = \emptyset$.
In each case, none of the unitaries adjoined are in $\cR_c(\Lambda)$, and the same holds true for their nontrivial products. 
\end{thm}

We make a few remarks before sketching the proof of the theorem. 
Our strategy for proving this theorem follows the approach used to prove Haag duality and similar statements for the toric code \cite{MR2956822, MR3135456}. 
The key to this approach is to show that the conditions of a theorem of Rieffel and van Daele are satisfied \cite{MR383096}. 
The recent paper \cite{2601.12409} delineates the model-dependent and model-independent parts of the argument in the case of a Pauli stabilizer code. 
Specifically, the model-dependent part of the argument is provided in \cite[Lem.~4.1]{2601.12409}. 
(For more general models, the same general approach can work but the proofs become more involved \cite{MR3426207, 2509.23734}.)
The details of showing this model-dependent part of the argument are somewhat technical, but the general physical picture is quite elegant. 
We therefore sketch only this general picture in what follows. 
We omit the model-independent part of the argument, which originally appeared in \cite{MR2956822} and can also be found in the proof of \cite[Thm.~4.2]{2601.12409}.

\begin{proof}[Proof sketch for \cref{thm:InclusionsForClusterState}]
We start with the case with only a single bounding ray $R$ with slope $\pm 1$, and we first assume that $\arg(\Lambda) < \pi$.\footnote{Note that with only a single bounding ray with slope $\pm 1$, the case $\arg(\Lambda) = \pi$ is not possible.}
Note that $Z_{v_R} K_{\gamma_R} \in \cR_c(\Lambda^c)'$, so it suffices to show that $\cR_c(\Lambda^c)' \subseteq \cR_c(\Lambda) \vee \{Z_{v_R} K_{\gamma_R} \}$. 
By the arguments in \cite{MR2956822, MR3135456}, it suffices to show the following: for any ``boundary excitation" $S\Omega$ with $S \in \cR_c(\Lambda^c)$, there exists $S' \in \cR_c(\Lambda) \vee \{Z_{v_R} K_{\gamma_R} \}$ with $S'\Omega = S\Omega$, and the same holds with the roles of $\cR_c(\Lambda^c)$ and $\cR_c(\Lambda) \vee \{Z_{v_R} K_{\gamma_R} \}$ reversed.\footnote{In order for this proof strategy to work, we must also have that the map $S \mapsto S'$ is $*$-preserving. 
This will be true for us, although we do not provide a proof of this fact since it is more technical.} 
By ``boundary excitations" we mean Pauli monomials that commute with all stabilizers in $\cR_c(\Lambda^c)$ or $\cR_c(\Lambda) \vee \{Z_{v_R} K_{\gamma_R} \}$ but do not commute with stabilizers that cross the boundary.
Most boundary excitations are easy to move from one side to the other; the crucial exception is a boundary excitation given by a single Pauli $Z$ matrix acting along the boundary ray $R$. 
For such $Z$ excitations acting on a vertex $v$ on the $\Lambda^c$ side, the operator $S' = Z_{v} K_{\gamma}$ works, where $\gamma$ is obtained by extending or shrinking $\gamma_R$ so that $v$ is the only vertex in $\Lambda^c \cap \Gamma$ on which $K_\gamma$ acts nontrivially.\footnote{To picture $K_\gamma$, replace $v_R$ and $\gamma_R$ with $v$ and $\gamma$ in \cref{fig:SmallAngleConeBoundaryRayGenerators}.}
(We say that $K_\gamma$ acts nontrivially at a vertex if eventually every $K_{\gamma_n}$ acts nontrivially at that vertex for an increasing sequence $(\gamma_n)$ of finite paths such that $\bigcup \gamma_n = \gamma$.)
Indeed, $S' \in \cR_c(\Lambda) \vee \{Z_{v_R}K_{\gamma_R}\}$ since $S'$ differs from $Z_{v_R}K_{\gamma_R}$ by local operators supported in $\Lambda \cap \Gamma$, and $S'\Omega = Z_{v} K_{\gamma} \Omega=Z_v \Omega$.
For a single $Z$ boundary excitation on the $\Lambda$ side, one can first move the excitation to the apex of the cone (\cref{fig:ODBR-ExcitationMove-ToApex}). 
Then, since $\arg(\Lambda) < \pi$, 
the excitation can be easily moved to the other side with a stabilizer operator along the boundary (\cref{fig:ODBR-ExcitationMove-ToOtherSize}). 

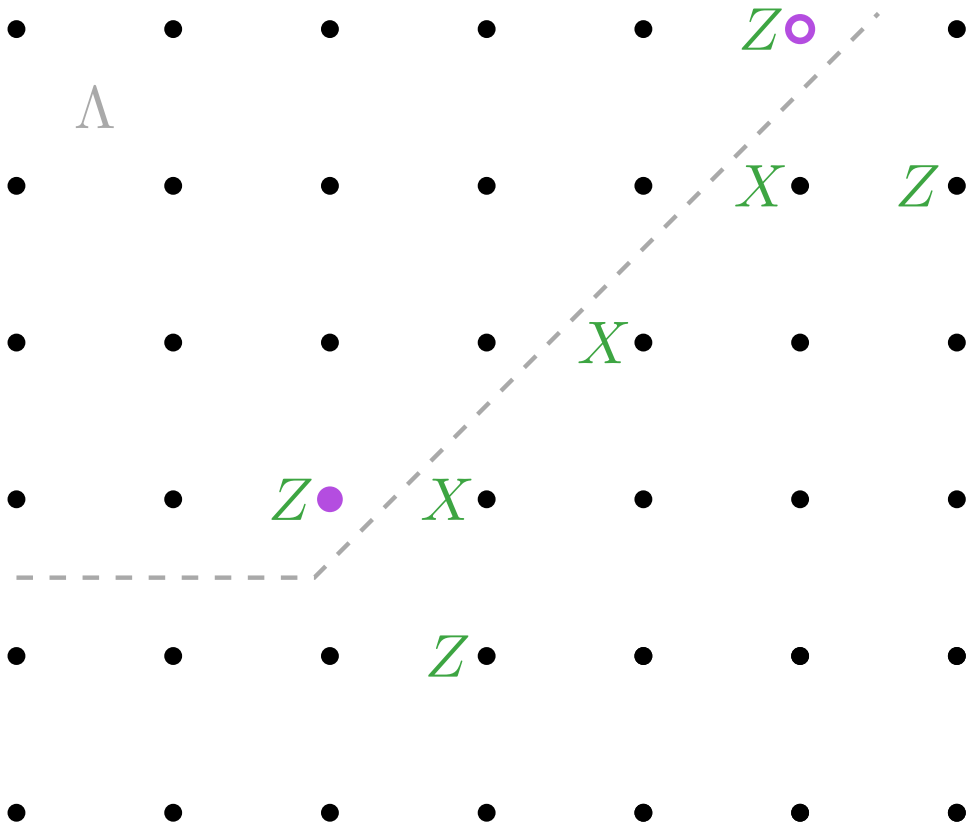
\begin{figure}[!ht]
\begin{subfigure}[t]{0.4\linewidth}
\resizebox{\linewidth}{!}{
\begin{tikzpicture}
\foreach \n in {0, ..., 4}
{
\foreach \m in {0, 1}
{
\filldraw (\n, \m) circle (0.05cm);
}
\foreach \m in {3,..., 5}
{
\filldraw (\n, \m) circle (0.05cm);
}
}
\foreach \n in {0, 1}
{
\filldraw (\n, 2) circle (0.05cm);
}
\filldraw[violet!70!white] (2, 2) circle (0.075cm);
\foreach \n in {3, 4}
{
\filldraw (\n, 2) circle (0.05cm);
}
\foreach \n in {4, ..., 6}
{
\foreach \m in {0, 1}
{
\filldraw (\n, \m) circle (0.05cm);
}
}
\foreach \n in {5, ..., 6}
{
\foreach \m in {0, ..., 4}
{
\filldraw (\n, \m) circle (0.05cm);
}
}
\draw[very thick, violet!70!white] (5,5) circle (0.075cm);
\filldraw (6, 5) circle (0.05cm);
\node[AroDarkGreen] at (1.75, 2) {$Z$};
\node[AroDarkGreen] at (2.75, 1) {$Z$};
\node[AroDarkGreen] at (4.75, 5) {$Z$};
\node[AroDarkGreen] at (5.75, 4) {$Z$};
\foreach \n in {2,...,4}
{
\node[AroDarkGreen] at (\n +.75, \n) {$X$};
}
\draw[thick, dashed, AroGray] (0, 1.5) -- (1.9, 1.5) -- (5.5, 5.1);
\node[AroGray] at (.5, 4.5) {$\Lambda$};
\end{tikzpicture}
}
\caption{Moving a single $Z$ boundary excitation at the large unfilled purple vertex (on the $\Lambda$ side) to the large filled purple vertex at the apex of $\Lambda$.}
\label{fig:ODBR-ExcitationMove-ToApex}
\end{subfigure}
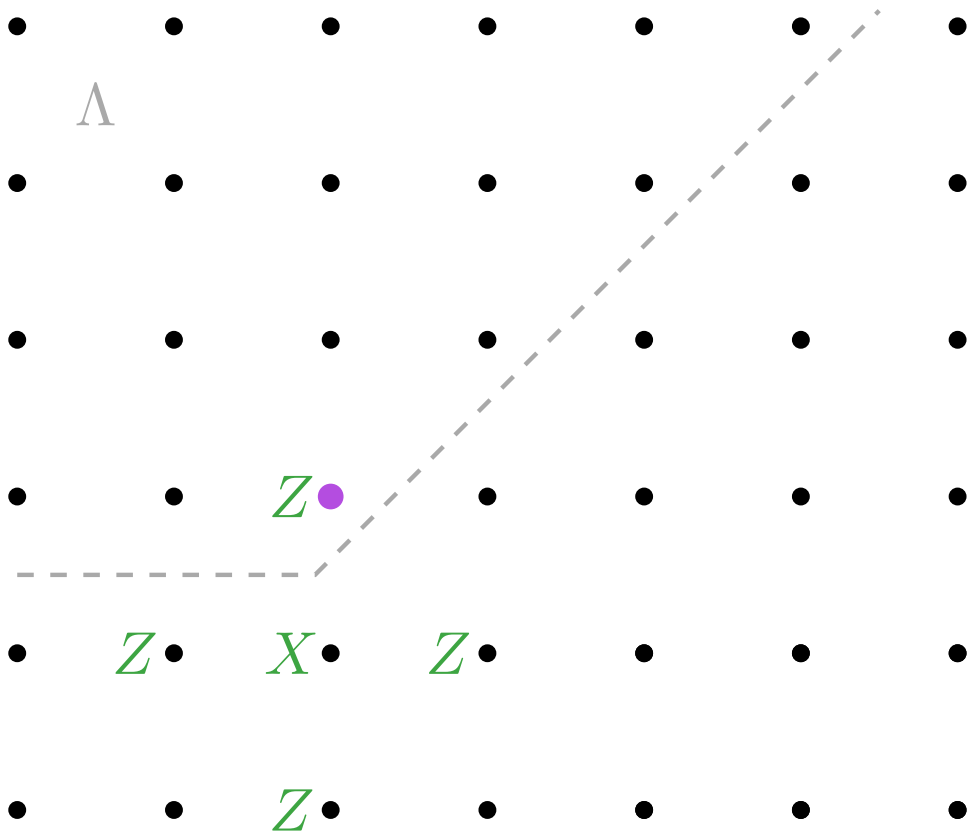
\hspace{5mm}
\begin{subfigure}[t]{0.4\linewidth}
\resizebox{\linewidth}{!}{
\begin{tikzpicture}
\foreach \n in {0, ..., 4}
{
\foreach \m in {0, 1}
{
\filldraw (\n, \m) circle (0.05cm);
}
\foreach \m in {3,..., 5}
{
\filldraw (\n, \m) circle (0.05cm);
}
}
\foreach \n in {0, 1}
{
\filldraw (\n, 2) circle (0.05cm);
}
\filldraw[violet!70!white] (2, 2) circle (0.075cm);
\foreach \n in {3, 4}
{
\filldraw (\n, 2) circle (0.05cm);
}
\foreach \n in {4, ..., 6}
{
\foreach \m in {0, 1}
{
\filldraw (\n, \m) circle (0.05cm);
}
}
\foreach \n in {5, ..., 6}
{
\foreach \m in {0, ..., 4}
{
\filldraw (\n, \m) circle (0.05cm);
}
}
\filldraw (5,5) circle (0.05cm);
\filldraw (6, 5) circle (0.05cm);
\node[AroDarkGreen] at (1.75, 2) {$Z$};
\node[AroDarkGreen] at (.75, 1) {$Z$};
\node[AroDarkGreen] at (1.75, 0) {$Z$};
\node[AroDarkGreen] at (2.75, 1) {$Z$};
\node[AroDarkGreen] at (1.75, 1) {$X$};
\draw[thick, dashed, AroGray] (0, 1.5) -- (1.9, 1.5) -- (5.5, 5.1);
\node[AroGray] at (.5, 4.5) {$\Lambda$};
\end{tikzpicture}
}
\caption{Moving the $Z$ excitation at the large purple vertex at the apex of $\Lambda$ to the other side.}
\label{fig:ODBR-ExcitationMove-ToOtherSize}
\end{subfigure}
\caption{How to move single $Z$ boundary excitations on the $\Lambda$ side to $\Lambda^c$, when $\arg(\Lambda) < \pi$.}
\label{fig:ExcitationMove-OneDiagonalBoundaryRay}
\end{figure}

In the case where $\arg(\Lambda) > \pi$, the argument is very similar. 
One basically interchanges the roles of $\Lambda$ and $\Lambda^c$ in the above argument, with one important modification. 
In this case, one is not able to move a single $Z$ excitation on the $\Lambda$ side acting along the boundary ray $R$. 
However, the operator $K_{\gamma_R}$ will anticommute with such an excitation, so these excitations are ruled out. 
Indeed, as pictured in \cref{fig:LargeAngleConeBoundaryRayGenerators}, the path $\gamma_R$ includes every boundary vertex in $\Lambda \cap \Gamma$ along the boundary ray $R$, and $K_{\gamma_R}$ acts as $X$ on each of these vertices. 

We now verify that the unitary we have adjoined to $\cR_c(\Lambda)$ to obtain $\cR_c(\Lambda^c)'$ does not live in $\cR_c(\Lambda)$. 
Since we know that $\cR_c(\Lambda) \subsetneq \cR_c(\Lambda^c)'$ by \cref{prop:DiagonalCutViolationOfUoP}, this is immediate in this case. 
However, we provide a more detailed argument as well since we will use it in the case of two bounding rays with slope $\pm 1$. 
We begin by analyzing the case where $\arg \Lambda < \pi$. 
In this case, we adjoin the generator $Z_{v_R} K_{\gamma_R}$. 
Now, $\arg (\Lambda^c)^\circ > \pi$, so by the argument above there exists a half-infinite path $\widehat{\gamma} \subset \Lambda^c \cap \Gamma$ along the ray $R$ such that $K_{\widehat\gamma} \subset \cR_c(\Lambda)'$.
In particular, $v_R \in \widehat{\gamma}$. 
(For an illustration of these paths, a representative cone $\Lambda$ with $\arg \Lambda < \pi$ is shown in  \cref{fig:SmallAngleConeBoundaryRayGenerators}. 
The complement of this cone is depicted in \cref{fig:LargeAngleConeBoundaryRayGenerators}, and the half-infinite path depicted there is one possible choice for $\widehat{\gamma}$.)
Since $v_R \in \widehat{\gamma}$, we have that $[Z_{v_R}K_{\gamma_R}, K_{\widehat{\gamma}}] \neq 0$, so $Z_{v_R}K_{\gamma_R} \notin \cR_c(\Lambda)$. 
The case where $\arg \Lambda > \pi$ follows by interchanging the roles of $\Lambda$ and $\Lambda^c$ in the above argument. 

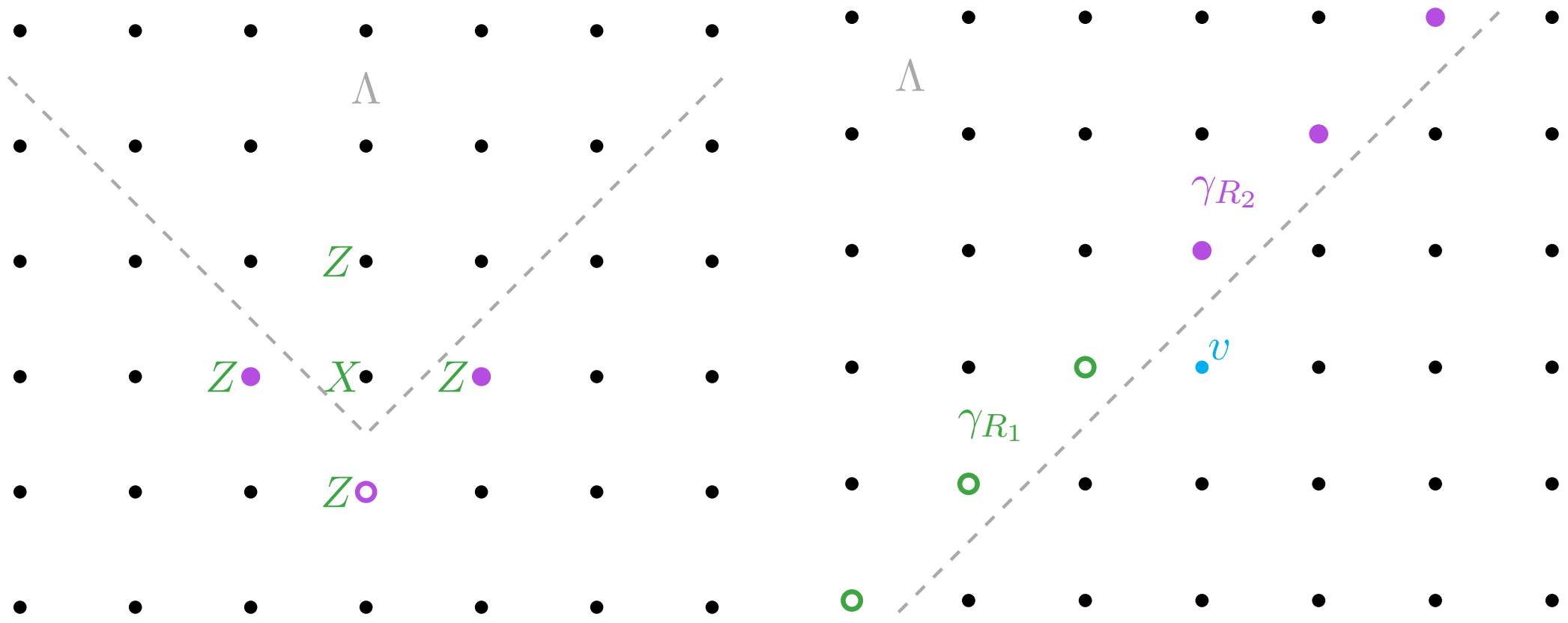
\begin{figure}[!ht]
\begin{subfigure}[t]{0.4\linewidth}
\resizebox{\linewidth}{!}{
\begin{tikzpicture}
\foreach \n in {0, 1}
{
\foreach \m in {0, ..., 5}
{
\filldraw (\n, \m) circle (0.05cm);
}
}
\foreach \n in {2, ..., 4}
{
\filldraw (\n, 0) circle (0.05cm);
\foreach \m in {3, ..., 5}
\filldraw (\n, \m) circle (0.05cm);
}
\filldraw[violet!70!white] (2, 2) circle (0.075cm);
\filldraw[violet!70!white] (4, 2) circle (0.075cm);
\draw[very thick, violet!70!white] (3, 1) circle (0.075cm);
\filldraw (2, 1) circle (0.05cm);
\filldraw (4, 1) circle (0.05cm);
\filldraw (3, 2) circle (0.05cm);
\foreach \n in {5, 6}
{
\foreach \m in {0, ..., 5}
{
\filldraw (\n, \m) circle (0.05cm);
}
}
\node[AroDarkGreen] at (2.75, 3) {$Z$};
\node[AroDarkGreen] at (1.75, 2) {$Z$};
\node[AroDarkGreen] at (2.75, 1) {$Z$};
\node[AroDarkGreen] at (3.75, 2) {$Z$};
\node[AroDarkGreen] at (2.8, 2) {$X$};
\draw[thick, dashed, AroGray] (-.1, 4.6) -- (3, 1.5) -- (6.1, 4.6);
\node[AroGray] at (3, 4.5) {$\Lambda$};
\end{tikzpicture}
}
\caption{Turning a $Z$ excitation (large unfilled purple vertex) at the apex of $\Lambda$ on the $\Lambda^c$ side into two boundary $Z$ excitations (large filled purple vertices) on the $\Lambda^c$ side, when $\arg(\Lambda) = \pi/2$.}
\label{fig:DiagonalQuadrant}
\end{subfigure}
\hspace{5mm}
\begin{subfigure}[t]{0.4\linewidth}
\resizebox{\linewidth}{!}{
\begin{tikzpicture}
\foreach \n in {0, ..., 2}
{
\foreach \m in {0, ..., 5}
{
\ifnum \n = \m
\draw[very thick, AroDarkGreen] (\n, \m) circle (0.075cm);
\else
\filldraw (\n, \m) circle (0.05cm);
\fi
}
}
\foreach \n in {4, ..., 6}
{
\foreach \m in {0, ..., 5}
{
\ifnum \n = \m
\filldraw[violet!70!white] (\n, \m) circle (0.075cm);
\else
\filldraw (\n, \m) circle (0.05cm);
\fi
}
}
\foreach \m in {0, 1, 4, 5}
{
\filldraw (3, \m) circle (0.05cm);
}
\filldraw[violet!70!white] (3, 3) circle (0.075cm);
\filldraw[cyan] (3, 2) circle (0.05cm);
\node[AroDarkGreen] at (1.2, 1.5) {$\gamma_{R_1}$};
\node[violet!70!white] at (3.2, 3.5) {$\gamma_{R_2}$};
\node[cyan] at (3.15, 2.15) {$v$};
\draw[thick, dashed, AroGray] (.4, -.1) -- (5.6, 5.1);
\node[AroGray] at (.5, 4.5) {$\Lambda$};
\end{tikzpicture}
}
\caption{Boundary paths $\gamma_{R_1}$ and $\gamma_{R_2}$ for which $v_{R_1} = v_{R_2} \eqqcolon v$, when $\arg(\Lambda) = \pi$.
Observe that $\gamma_{R_1}\cup \gamma_{R_2} \eqqcolon \gamma$ includes every boundary vertex in $\Lambda \cap \Gamma$.}
\label{fig:DiagonalHalfPlane}
\end{subfigure}
\caption{Illustrations for cones $\Lambda$ having two bounding rays $R_1$ and $R_2$ with slope $\pm 1$.
The gray dashed lines indicate the boundary of $\Lambda$.}
\label{fig:TwoDiagonalBoundingRays}
\end{figure}

The argument for the case of two bounding rays with slope $\pm 1$ is very similar. 
We briefly point out features unique to these situations. 
In this case, we have that $\arg(\Lambda) \in \{\pi/2, \pi, 3\pi/2\}$. 
If $\arg(\Lambda) = \pi/2$, then a single $Z$ excitation at the apex of the cone on the $\Lambda^c$ side can be turned into two boundary $Z$ excitations, one along each bounding ray, at the cost of operators supported in $\Lambda$ (\cref{fig:DiagonalQuadrant}). 
This case can now be treated with the techniques used for the case with one bounding ray. 
If $\arg(\Lambda) = \pi$, then we can take $v_{R_1} = v_{R_2}$ for the two bounding rays $R_1$ and $R_2$ (\cref{fig:DiagonalHalfPlane}). 
We then have that $Z_{v_{R_1}} K_{\gamma_{R_1}} Z_{v_{R_2}} K_{\gamma_{R_2}} = K_{\gamma}$, where $\gamma \coloneqq \gamma_{R_1} \cup \gamma_{R_2}$. 
The operator $K_\gamma$ can be used to rule out single $Z$ boundary excitations on the $\Lambda$ side, since $\gamma$ contains every boundary vertex on the $\Lambda$ side and $K_\gamma$ acts as $X$ on all vertices in $\gamma$. 
Moving $Z$ boundary excitations from the $\Lambda^c$ side to the $\Lambda$ side works as before. 
Finally, the case where $\arg(\Lambda) = 3\pi/2$ uses the same argument as the case where $\arg(\Lambda) > \pi$ and there is only one bounding ray with slope $\pm 1$.

It remains to show that each of the unitaries we adjoined is not in $\cR_c(\Lambda)$ and that the same holds for their nontrivial products.
If $\arg \Lambda \in \{\pi/2, 3\pi/2\}$, we can apply the argument from before to each of the two bounding rays of $\Lambda$. 
If $\arg \Lambda = \pi$, we choose $R_1$ and $R_2$ so that $v_{R_1} = v_{R_2}$ and hence $\gamma_{R_1} \cup \gamma_{R_2} \eqqcolon \gamma$ is a bi-infinite path, as depicted in \cref{fig:DiagonalHalfPlane}. 
Then $Z_{v_{R_1}} K_{\gamma_{R_1}} Z_{v_{R_2}} K_{\gamma_{R_2}} = K_{\gamma}$. 
We can also apply this argument to $\Lambda^c$ since $\arg (\Lambda^c)^\circ = \pi$. 
The bi-infinite path in $\Lambda^c$ obtained in this way plays the role $\widehat{\gamma}$ does in the case of a single bounding ray with slope $\pm 1$. 
The argument from before can now be easily adapted to show that none of $Z_{v_{R_1}} K_{\gamma_{R_1}}, Z_{v_{R_2}} K_{\gamma_{R_2}},K_{\gamma}$ are in $\cR_c(\Lambda)$.
\end{proof}

We now characterize the inclusion $\cR_c(\Lambda) \subset \cR_c(\Lambda^c)'$ as a crossed product. 
We first note the following lemma (cp.~\cite[p.~163]{kosakiCharacterizationCrossedProduct1989}).

\begin{lem}
\label[lemma]{lem:UnitariesGivingOuterActions}
Let $M_1, M_2 \subset B(\cH)$ be von Neumann algebras such that $M_1 \subset M_2'$ and $M_1 \vee M_2 = B(\cH)$. 
Suppose $u \in M_2' \setminus M_1$ is a unitary satisfying that $uM_1u^* = M_1$. 
Then $\Ad(u) \colon M_1 \to M_1$ is an outer automorphism. 
\end{lem}

\begin{proof}
We show the contrapositive. 
Specifically, we suppose $u \in M_2'$ is a unitary such that $\Ad(u) \colon M_1 \to M_1$ is an inner automorphism. 
We claim that $u \in M_1$. 
Since $\Ad(u) \colon M_1 \to M_1$ is inner, there exists a unitary $v \in M_1$ such that $\Ad(u) = \Ad(v)$, i.e., for every $x \in M_1$, $uxu^* = vxv^*$. 
In particular, we have that $v^*u \in M_1'$. 
Moreover, since $u \in M_2'$ and $v \in M_1 \subseteq M_2'$, we have that $v^*u \in M_2'$. 
But since $M_1\vee M_2 = B(\cH)$, we have that $M_1' \cap M_2' = \bbC$. 
Hence $v^*u \in \bbC$, so $u \in M_1$.
\end{proof}

\begin{cor}
\label[corollary]{cor:ClusterStateInclusionCrossedProduct}
Suppose $\Lambda$ is a cone with a bounding ray with slope $\pm 1$. 
Then $\cR_c(\Lambda^c)' \cong \cR_c(\Lambda) \rtimes \bbZ_2$ if there is only one bounding ray with slope $\pm 1$ and $\cR_c(\Lambda^c)' \cong \cR_c(\Lambda) \rtimes (\bbZ_2 \times \bbZ_2)$ if both bounding rays have slope $\pm 1$.
\end{cor}

\begin{proof}
To see that the algebras $\cR_c(\Lambda^c)'$ have the desired crossed product characterization, it suffices by \cite[Exer.~X.1.1]{MR1943006} to show that the group of unitaries we adjoined to $\cR_c(\Lambda)$ induces outer actions on $\cR_c(\Lambda)$. 
Note that for each $u \in \cR_c(\Lambda^c)'$ that was adjoined to $\cR_c(\Lambda)$ in \cref{thm:InclusionsForClusterState}, we have that $\supp(uxu^*) = \supp(x)$ for every $x \in \fA_{\loc}$. 
Hence we have that $u\cR_c(\Lambda) u^* = \cR_c(\Lambda)$. 
Furthermore, none of the unitaries adjoined in \cref{thm:InclusionsForClusterState} live in $\cR_c(\Lambda)$ and the same holds true for their nontrivial products. 
Hence by \cref{lem:UnitariesGivingOuterActions}, each of these unitaries gives an outer action on $\cR_c(\Lambda)$, as desired. 
\end{proof}

We now discuss for which inclusions there exist $\omega_c$-preserving conditional expectations from $\cR_c(\Lambda^c)'$ onto $\cR_c(\Lambda)$. 
Clearly, this is only interesting when Haag duality fails. Hence, suppose $\Lambda$ is a cone with a bounding ray with slope $\pm 1$. 
Since $\cR_c(\Lambda) \subset \cR_c(\Lambda^c)'$ is an irreducible subfactor, there is at most one conditional expectation $\cE_\Lambda \colon \cR_c(\Lambda^c)' \to \cR_c(\Lambda)$. 

Given \cref{cor:ClusterStateInclusionCrossedProduct}, we have that $\cE_\Lambda$ exists and sends each of the adjoined unitaries to $0$. 
The characterization of $\cR_c(\Lambda^c)'$ in \cref{thm:InclusionsForClusterState} shows that $\omega_c \circ \cE_\Lambda = \omega_c$ if none of the adjoined unitaries or their nontrivial products is of the form $K_\gamma$ for some half-infinite or bi-infinite path $\gamma$. 
By the proof of \cref{thm:InclusionsForClusterState}, this is the case if and only if $\arg \Lambda < \pi$. 

In other words, if $\Lambda$ is a diagonal half-plane, then no $\omega_c$-preserving conditional expectation exists for the inclusions $\cR_c(\Lambda) \subset \cR_c(\Lambda^c)'$, nor for the inclusion $\cR_c(\Lambda^c) \subset \cR_c(\Lambda)'$, while if $\arg \Lambda < \pi$ there exists an $\omega_c$-preserving conditional expectation $\cR_c(\Lambda^c)' \to \cR_c(\Lambda)$. However, since Haag duality fails it follows by a result in \cite{luijkQuantumSteeringEquivalent2026} that the unique conditional expectation $\cR_c(\Lambda)' \to \cR_c(\Lambda^c)$ does not preserve $\omega_c$.

Recall that if $M_1,M_2$ are commuting von Neumann algebras on  a Hilbert space $\cH$ and $\Omega\in\cH$ is a unit vector which induces states $\omega_j$ on $M_j$, then any POVM $(e_x)_x$ (i.e., a collection of positive operators with $\sum_x e_x = 1$) in $M_2$ induces an enesemble
\begin{align}
    \omega_{1,x} = \langle\Omega, \placeholder\, e_x \Omega\rangle 
\end{align}
of the state $\omega_1$ on $M_1$. 
As discussed in the introduction, we say that $M_2$ can steer $M_1$ if every ensemble of $\omega_1$ can be induced in this way. 
\cite{luijkQuantumSteeringEquivalent2026} showed that this is possible precisely if there exists a conditional expectation $M_2' \to M_1$ that preserves the state $\hat\omega_1 = \langle\Omega,\placeholder \Omega\rangle |_{M_2'}$. 

We thus see that for the cluster state, if $\Lambda$ is a diagonal half-plane neither $\Lambda$ can steer $\Lambda^c$ nor $\Lambda^c$ can steer $\Lambda$, while if $\Lambda$ has one bounding ray of slope $\pm 1$, but $\arg \Lambda<\pi$, then $\Lambda^c$ can steer $\Lambda$, but $\Lambda$ cannot steer $\Lambda^c$.

\printbibliography
\end{document}